\documentclass[]{antgroup}
\PassOptionsToPackage{numbers, compress}{natbib}
\usepackage{antgroup}

\usepackage{graphicx}
\usepackage{tikz}
\usepackage{todonotes}
\usepackage{multirow}
\usepackage{amsmath}
\usepackage{cleveref}
\usepackage{subcaption}
\usepackage{multicol}
\usepackage{amssymb}
\usepackage{array}
\usepackage{bm}
\usepackage{enumitem}
\usepackage{algorithm}
\usepackage{algpseudocode}
\usepackage{tabularx}
\usepackage{bbm}
\usepackage{makecell}

\usepackage{colortbl}

\usepackage[normalem]{ulem}
\useunder{\uline}{\ul}{}

\usepackage{amsmath,amsfonts,bm}

\def\eqref#1{equation~\ref{#1}}

\def\1{\bm{1}}

\DeclareMathAlphabet{\mathsfit}{\encodingdefault}{\sfdefault}{m}{sl}
\SetMathAlphabet{\mathsfit}{bold}{\encodingdefault}{\sfdefault}{bx}{n}

\newcommand*\justify{%
  \fontdimen2\font=0.4em
  \fontdimen3\font=0.2em
  \fontdimen4\font=0.1em
  \fontdimen7\font=0.1em
  \hyphenchar\font=`\-
}

\renewcommand{\texttt}[1]{%
  \begingroup
  \ttfamily
  \begingroup\lccode`~=`/\lowercase{\endgroup\def~}{/\discretionary{}{}{}}%
  \begingroup\lccode`~=`[\lowercase{\endgroup\def~}{[\discretionary{}{}{}}%
  \begingroup\lccode`~=`.\lowercase{\endgroup\def~}{.\discretionary{}{}{}}%
  \catcode`/=\active\catcode`[=\active\catcode`.=\active
  \justify\scantokens{#1\noexpand}%
  \endgroup
}

\usepackage{amsmath}
\usepackage{amssymb}
\usepackage{amsfonts}                               
\usepackage{amsthm}
\usepackage[mathcal]{eucal}
\usepackage{mathrsfs}
\usepackage{bm}                                     
\usepackage{blkarray}                               
\usepackage{nicefrac}                               

\usepackage{wrapfig}
\usepackage{graphicx}                               
\usepackage{caption}
\usepackage{cleveref}

\usepackage{tikz}                                          
\usepackage{circuitikz}
\usetikzlibrary{patterns,snakes}
\usetikzlibrary{positioning,calc,fit,decorations.pathmorphing,shapes.geometric, shapes.gates.logic.US, calc}
\usetikzlibrary{arrows,arrows.meta,decorations.markings,shapes,shapes.arrows}
\usetikzlibrary{decorations,decorations.pathreplacing}
\usetikzlibrary{backgrounds}
\usepackage{filecontents}                           
\usepackage{pgfplots}
\usepackage{pgfplotstable}
\usepgfplotslibrary{groupplots}
\usepackage{scalefnt}
\pgfplotsset{compat=newest}

\usepackage{xcolor}
\definecolor{firstcolor}{HTML}{C3423F}
\definecolor{secondcolor}{HTML}{2A4B8C}

\newcommand{\github}{\raisebox{-1.5pt}{\includegraphics[height=1.05em]{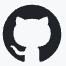}}}
\newcommand{\hf}{\raisebox{-1.5pt}{\includegraphics[height=1.05em]{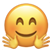}}}

\title{LLaDA3.0-Live: Listening, Speaking, and Delegating in Real-Time Full Duplex}

\author{
    Haoxing Chen$^{1\dagger}$, Kun Chen$^{1}$, Xueyi Chen$^{1}$, Zhiyu Cui$^{2}$, Jinjie Gu$^{2}$, Zhangxuan Gu$^{3}$, Yuge Huang$^{3}$, \\Yilei Jiang$^{1}$, Zhenzhong Lan$^{1\dagger}$, Hao Li$^{2}$, Jianguo Li$^{1\dagger}$, Yuke Li$^{2}$, Huabin Liu$^{1}$, Haoxuan Liu$^{2}$, Kaiyang Liu$^{2}$, \\
    Jian Liu$^{3}$, Lin Liu$^{1}$, Zihang Liu$^{3}$, Yuxuan Lou$^{1}$, Yuxin Ma$^{1}$, Guobin Ma$^{2}$, 
    Xiusong Sun$^{2}$, Renhe Sun$^{3}$, \\Ye Tao$^{2}$, Qi Wang$^{1}$, Huanyu Wang$^{1}$, Weiqiang Wang$^{3}$, Lingxiao Wei$^{1}$, Jincenzi Wu$^{3}$, Rumeng Wu$^{2}$,\\ Yipeng Xing$^{1}$, Chenyi Yan$^{1}$, Kai Yang$^{1}$, Yingtao Zhang$^{1}$, Zhihui Zhang$^{2}$, Yuan Zhou$^{2}$, Liwang Zhu$^{1}$, Pengcheng Zhu$^{2\dagger}$
}
\footnotetext{Authors are listed in alphabetical order based on last name. $\dagger$ indicates tech-leaders.}

\affiliation{\{$^1$Inclusion AI,~~~$^2$AntAfu,~~~$^3$Venus Team\} Ant Group}

\begin{document}
\maketitle
\begin{abstract}

We introduce LLaDA3.0-Live, an open-source full-duplex speech-to-speech model integrating a streaming audio encoder, a 7.9B mixture-of-experts language backbone Thinker (1.3B active), and an expressive streaming audio decoder (Talker). 
Designed for real-time interaction, it aligns perception, generation, and delegation along a unified causal timeline to handle pauses, backchannels, and interruptions. 
For advanced delegation such as search and computer-use agents, it decouples dialogue from background execution and information integration. 
To reduce latency, Thinker jointly optimizes autoregressive and block diffusion objectives in a shared backbone for self-speculative decoding, while Talker achieves ~10~ms first-frame latency with fine-grained control over prosody, emotion, dialects, and paralinguistics. 
LLaDA3.0-Live scores 94.3 on the Artificial Analysis Intelligence Index Conversational Dynamics benchmark (600~ms interruption and 990~ms resumption latencies) and 53 on Full-Duplex-Bench v3, while surpassing GPT-Realtime-2 in streaming speech synthesis quality.

\begin{center}
    \renewcommand{\arraystretch}{1.3}
    \begin{tabular}{rll}
        \github{} & \textbf{GitHub} & \url{https://github.com/inclusionAI/LLaDA3.0-Live} \\
        \hf{} & \textbf{HuggingFace Model} & \url{https://huggingface.co/inclusionAI/LLaDA3.0-Live} 
    \end{tabular}
\end{center}

\end{abstract}

\vspace{-1.ex}
\begin{figure}[htb!]
    \centering
    \hspace{-3.2ex}\includegraphics[width=0.8\linewidth]{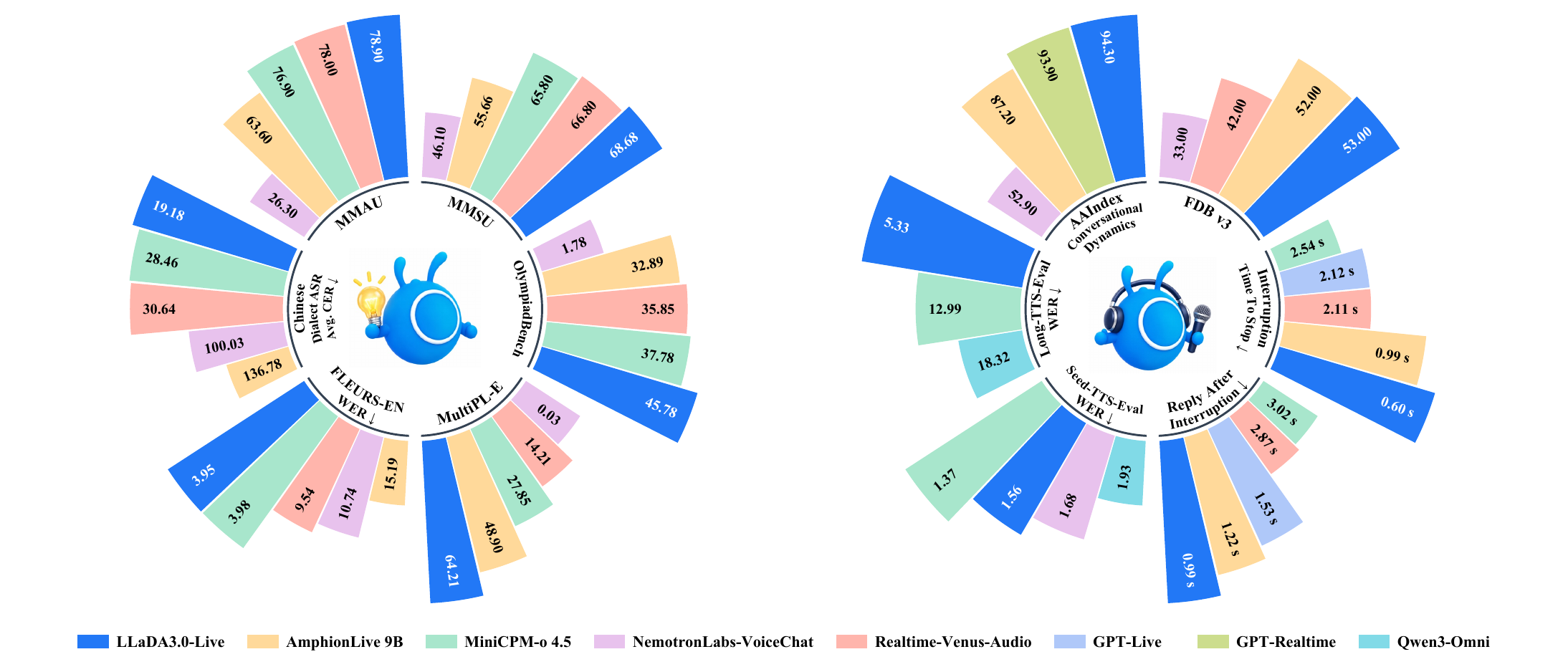} 
    \caption{Benchmark performance of LLaDA3.0-Live and baseline models across general capabilities (left) and real-time full-duplex interaction (right). Longer bars indicate better performance.}
    \label{fig:main}
\end{figure}
\newpage
\section{Introduction}
Voice agents~\citep{mimoaudio,stepaudio2,ming3audio} provide an efficient and natural interface for human-computer interaction. Driven by advances in large language models (LLMs)~\citep{xu2026deepseek,ling3,gpt63astra}, their architectures have evolved from traditional cascaded ASR--LLM--TTS pipelines to unified end-to-end speech-to-speech models. However, low-latency speech generation alone is insufficient to capture authentic conversational dynamics. Existing systems are predominantly confined to half-duplex operation, relying on voice activity detection (VAD) and waiting for user turn completion before responding. In contrast, human conversation is inherently full-duplex: interlocutors listen while speaking, coordinating turn-taking with fine-grained temporal precision amidst hesitations, overlapping speech, backchannels, and interruptions.

Supporting such interactions requires a system to continuously monitor the user while precisely regulating its own output. Specifically, users may pause mid-request, and vocalizations during model speech may signal either passive backchannels or substantive interruptions. Beyond turn-taking, complex queries demand deliberate reasoning without compromising responsiveness. Integrating external tools further compounds this challenge, as task execution frequently extends beyond the conversational turn that triggered it. Moreover, sustaining natural real-time interaction under strict latency budgets is constrained by the sequential decoding overhead of autoregressive language models and the need for low-latency, expressive streaming speech synthesis. Consequently, modeling full-duplex dynamics alongside asynchronous agent collaboration, efficient inference, and controllable streaming synthesis remains a fundamental challenge for real-time conversational AI.

We introduce LLaDA3.0-Live, an open-source full-duplex speech-to-speech model integrating a streaming audio encoder, a 7.9B mixture-of-experts (MoE) language backbone with 1.3B active parameters, and an expressive streaming audio decoder (Talker). Rather than relying on chained models or API handoffs, LLaDA3.0-Live coordinates continuous speech perception, ongoing spoken output, and asynchronous background tasks within a closed ``Listen, Respond, and Delegate'' loop. Its key designs are summarized as follows:
\begin{itemize}[leftmargin=16pt]
    \item \textbf{Designed for Real-Time Interaction with a Unified Causal Timeline.} LLaDA3.0-Live aligns user inputs, model outputs, internal delegation calls, and background execution results along a unified causal timeline, jointly predicting interaction control tokens, response text, and delegation requests. Consequently, turn-taking control, response generation, and task delegation no longer operate as sequential stages, but instead proceed in parallel throughout the dialogue. Listening persists throughout model speech and runs concurrently with responding: when the user provides brief backchannels, the model continues its current response without yielding the turn; when the user offers a correction, the model revises its upcoming output in real time, sustaining natural full-duplex conversation even as users pause, interject, or make corrections.
    \item \textbf{Designed for Asynchronous Delegation with Decoupled Background Execution.} When external capabilities are required, LLaDA3.0-Live asynchronously initiates background tasks without interrupting the ongoing conversation, spanning both task initiation and dynamic integration of execution outcomes into subsequent responses. When integrated with general computer-use agents (CUAs) such as Agent-Venus~\citep{venus2026agentvenus}, LLaDA3.0-Live further enables fine-grained cross-application operations, supporting real-time voice intervention, action correction, and goal adjustment during execution.
    \item \textbf{Designed for Efficient Inference with Diffusion-Powered Self-Speculative Decoding.} To accelerate generation without requiring an auxiliary draft model, LLaDA3.0-Live jointly optimizes autoregressive (AR) and block diffusion (BD) objectives within a shared backbone and output head. During inference, the BD path drafts multiple tokens in parallel, while the AR path verifies the entire block and accepts the longest prefix matching greedy decoding, with each audio segment encoded only once.
    \item \textbf{Designed for Expressive Streaming Speech Synthesis with Talker.} Talker supports low-latency streaming audio generation while providing fine-grained control over prosody, emotion, dialects, and paralinguistic features, ensuring expressive and natural spoken output in real time.
\end{itemize}

As shown in Figure~\ref{fig:main}, LLaDA3.0-Live is an open-source model achieving top-tier performance across five dimensions: general capability, full-duplex interaction, task delegation, streaming speech synthesis, and inference efficiency. In audio understanding, it performs competitively against both non-duplex models such as MiniCPM-o 4.5~\citep{cui2026minicpm} and full-duplex counterparts such as NemotronLabs-VoiceChat~\citep{balam2026nemotronlabs} and AmphionLive ~\citep{li2026amphionlive}. For full-duplex interaction, LLaDA3.0-Live attains 94.3 on the Artificial Analysis Intelligence Index Conversational Dynamics benchmark, with 600~ms interruption response and 990~ms post-interruption resumption latencies. For task delegation, it scores 53 on Full-Duplex-Bench v3, placing it at the forefront of open-source systems. In streaming speech synthesis, Talker achieves a first-frame latency of approximately 10~ms while surpassing GPT-Realtime-2 in synthesis quality. Finally, our self-speculative decoding scheme substantially reduces sequential decoding overhead, yielding notable gains in real-time inference efficiency.
\begin{figure}[tb]
    \centering
    \includegraphics[width=0.96\linewidth]{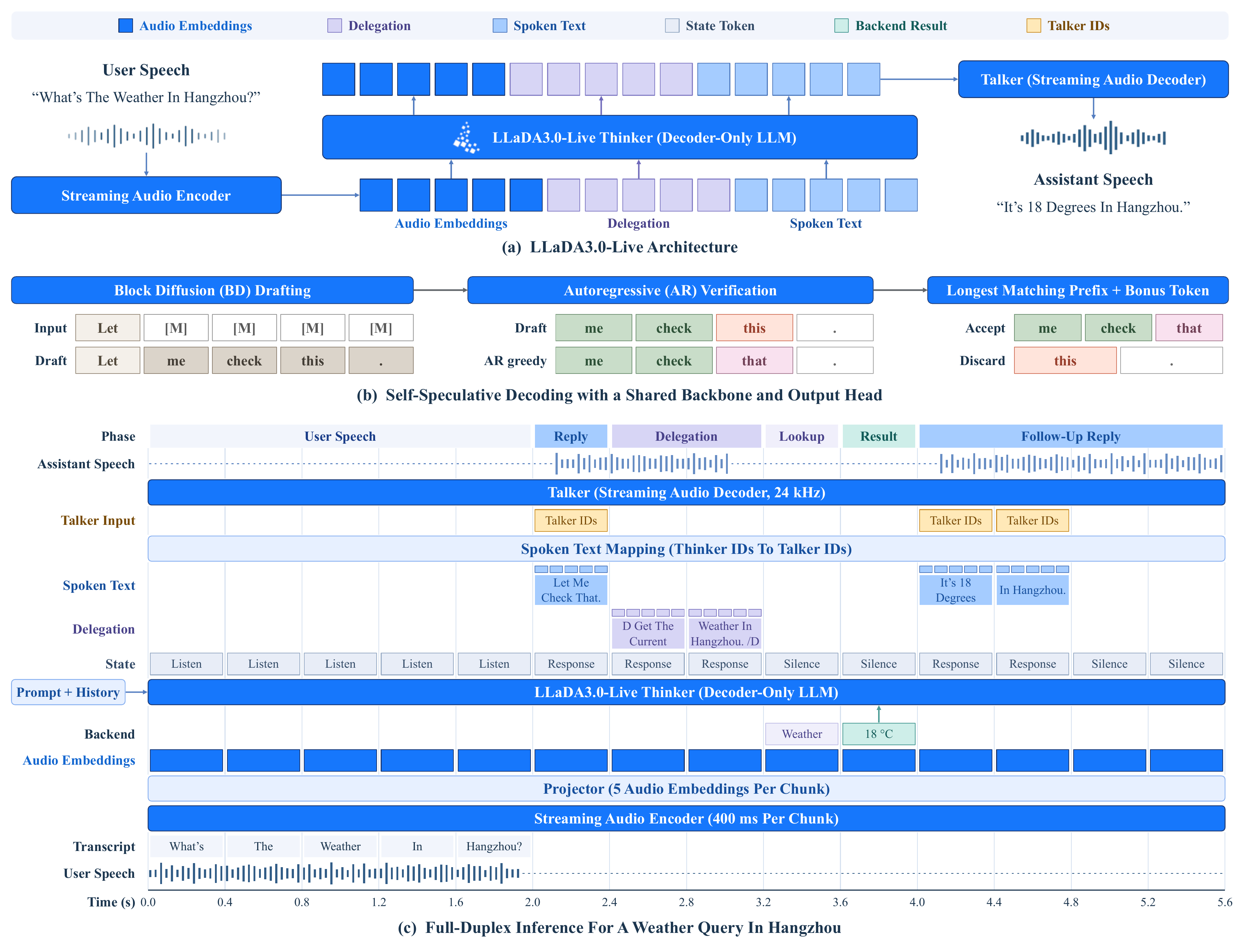}
    \caption{Architecture and inference of LLaDA3.0-Live.
    (a) The Thinker–Talker architecture supports simultaneous listening and speaking.
    (b) Self-speculative decoding with a shared backbone and output head. The Thinker drafts multiple tokens in parallel via block diffusion and verifies them autoregressively, accepting the longest prefix that matches its greedy predictions.
    (c) Full-duplex interaction with asynchronous task delegation. The Thinker issues a weather query while the Talker speaks and incorporates the returned result into the subsequent response. Each generation block contains five tokens. D and /D denote the \texttt{<delegation>} and \texttt{</delegation>} tags.}
    \label{fig:lladalive}
\end{figure}

\section{System Design}
\subsection{Model Architecture}

As illustrated in Figure~\ref{fig:lladalive}, LLaDA3.0-Live adopts a Thinker–Talker architecture comprising a streaming audio encoder, a decoder-only large language model (LLM), and a streaming audio decoder. Specifically, the streaming audio encoder continuously processes user audio, while the LLM tracks the evolving conversational context in real time and simultaneously generates agent responses alongside structured function calls. The generated responses are then converted into speech output via the streaming audio decoder. Working in tandem, these components enable the model to seamlessly support listening, transcription, reasoning, tool calling, and speech generation within a unified streaming architecture.

\textbf{Streaming audio encoder.} We initialize the streaming audio encoder with the Audio Transformer (AuT) from Qwen3-Omni~\citep{xu2025qwen3omni} and fine-tune it during training. AuT is an Attention Encoder-Decoder model with 0.6B parameters. During feature processing, audio Filter Bank (Fbank) features first undergo 8$\times$ downsampling via a Conv2D module before entering the attention layers, reducing the token rate to 12.5 Hz (i.e., one token every 80 ms). Subsequently, we employ a two-layer MLP projector (adapter) to project the output features of AuT into the input space of the LLM.

\textbf{Large language model.} The streaming audio encoder encodes streaming speech input from the user, whereas the LLM predicts textual responses and function-calling outputs of the agent. Leveraging a modality-agnostic Mixture-of-Experts (MoE) architecture, the language model backbone serves as a universal multi-task learner that dynamically allocates model capacity across modalities without requiring modality-specific architectural designs. Specifically, we adopt the Ling3.0-tiny~\citep{ling3} as the backbone of the Thinker module, which comprises 7.9B total parameters with only 1.3B activated per token. The model consists of 24 layers, interleaving linear Kimi Delta Attention (KDA)~\citep{KDA} and Gated Multi-Head Latent Attention (Gated MLA)~\citep{dpskv2,qiu2026gated} at a 3:1 ratio. Each MoE layer contains 128 routed experts and 1 shared expert, with only 8 routed experts dynamically activated alongside the shared expert per token during inference.

\textbf{Intra-block bidirectional linear attention.} To support both autoregressive (AR) and block diffusion (BD) modeling within a unified language model backbone, we retain the original causal attention mechanism in the AR pathway and extend the unidirectional KDA recurrence to an intra-block bidirectional recurrence (BiKDA) in the BD pathway. This design enables the model to exploit bidirectional context within each block while preserving causality across blocks.

Given a block of length $B$, the forward recurrence is initialized with the AR state preceding the current block, while the backward recurrence starts from a zero state at the end of the block. Let $S_i^{\rightarrow}$ and $S_i^{\leftarrow}$ denote the forward and backward states after processing position $i$, respectively. Given the normalized and scaled query vector $\tilde{q}_i$, the output at position $i$ is computed as
\begin{equation}
    o_i =
    \left(
        S_i^{\rightarrow} + S_{i+1}^{\leftarrow}
    \right)^{\top}
    \tilde{q}_i,
    \qquad
    S_{B+1}^{\leftarrow} = 0.
    \label{eq:live-bikda}
\end{equation}
The forward branch updates its state before readout, incorporating the historical prefix and positions $1,\ldots,i$ within the current block. Conversely, the backward branch performs readout before updating its state, covering only positions $i+1,\ldots,B$. Consequently, the contribution of the current position is counted exactly once when combining the two directional states.

Following the bidirectional token-wise short convolution design of Clover~\citep{clover}, we retain the original causal short convolutions for $Q$, $K$, and $V$ and introduce an additional zero-initialized right-looking convolution branch that operates exclusively on subsequent positions within the current block. The Gated MLA layers follow the same visibility constraints, ensuring that the BD pathway can access only the historical context preceding the current block and the masked input of the current block. During inference, only the AR pathway updates the cross-block cache.

\textbf{Self-speculative decoding.} Standard AR decoding generates only one new token per forward pass, resulting in a number of sequential forward passes that grows linearly with the response length. To reduce generation latency, we leverage the aforementioned intra-block bidirectional modeling capability to perform both drafting and verification within the same model. Given a confirmed prefix, the BD pathway generates multiple candidate tokens in parallel in a single forward pass. The AR pathway subsequently verifies the entire draft in parallel and accepts the longest contiguous prefix that matches its greedy predictions. Both pathways share the language model backbone, output head, and audio features, eliminating the need for a separate draft model and requiring each input audio chunk to be encoded only once.

\textbf{Streaming audio decoder.} The Talker incrementally converts text tokens generated by the Thinker into speech without waiting for the complete response. Built upon Qwen3-TTS~\citep{hu2026qwen3tts}, the Talker adopts a hierarchical autoregressive architecture operating on 16-codebook speech representations at 12.5~Hz. At each time step, the 28-layer backbone predicts the first codebook token conditioned on the available text and preceding speech frames. Following Drama 3~\citep{han2026fish}, we employ a Codebook Multi-Token Prediction module comprising four shared temporal layers and 15 codebook-specific layers to sequentially predict the residual tokens. Cross-frame causal attention further captures temporal acoustic dependencies. The resulting codec tokens are incrementally decoded into waveforms by a causal codec decoder.

\subsection{Full-Duplex Inference Harness}

\begin{figure}[htbp]
\centering
\includegraphics[width=\linewidth]{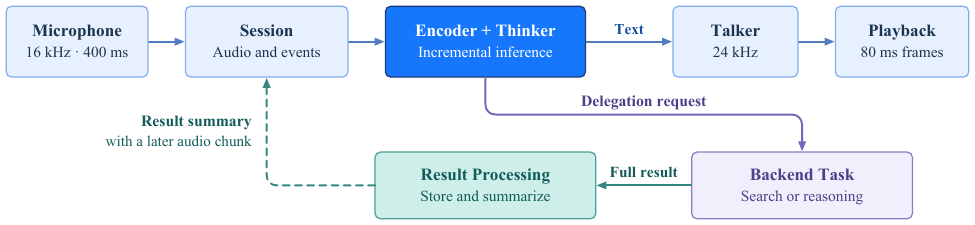}
\caption{Full-duplex inference harness. The upper path processes incoming audio every 400 ms while the Talker streams speech in 80 ms frames. The lower path executes delegated tasks asynchronously. The dashed arrow shows how a result summary rejoins the dialogue alongside a subsequent audio chunk.}
\label{fig:live-inference-harness}
\end{figure}

As shown in Figure~\ref{fig:live-inference-harness}, the inference harness coordinates audio capture, model inference, speech playback, and asynchronous backend execution. Our reference implementation uses SGLang streaming sessions for the Thinker and supports SGLang-Omni~\citep{sglangomni2026} for in-process autoregressive inference. Each session maintains its own input queue, model cache, and task history.

\noindent\textbf{Streaming interaction.}
At inference time, the client streams 16~kHz mono audio in 400~ms chunks, including pauses. The streaming audio encoder combines the current CNN features with cached features from up to eight preceding chunks and passes only the five current audio embeddings to the Thinker. The Thinker reuses its attention cache and recurrent state across chunks. Conditioned on the audio, system prompt, dialogue history, and any new backend events, it first predicts one of four interaction states (\texttt{listen}, \texttt{silence}, \texttt{response}, or \texttt{backchannel}). In the latter two states, it can emit up to five tokens of spoken text per chunk.

\noindent\textbf{Full-duplex speech generation.}
Text tokens intended for spoken delivery are incrementally mapped to the vocabulary of the Talker and converted into 24~kHz speech in 80~ms frames. The client reports playback progress so that the gateway can limit the amount of audio sent ahead of playback to 400~ms by default. During synthesis and playback, the Thinker continues to process incoming audio and distinguish brief backchannels from interruptions. When the Thinker yields the floor, the server cancels synthesis and the client discards buffered and late-arriving frames from the canceled stream.

\noindent\textbf{Asynchronous task delegation.}
For tasks requiring backend execution, the Thinker first generates a brief spoken acknowledgment, followed by a delegation request enclosed within \texttt{<delegation>} and \texttt{</delegation>} tags. The harness buffers the request across chunks and excludes it from speech synthesis. Once the closing tag arrives, the harness validates the request and dispatches it asynchronously. The Thinker continues to listen and respond while the task runs. The harness stores detailed results separately and supplies the latest relevant task summary alongside a subsequent audio chunk. The Thinker uses the summary and the latest dialogue to decide when and how to respond.

In the Hangzhou example in Figure~\ref{fig:lladalive}(c), the Thinker formulates the query while the acknowledgment is playing. If the user interjects with \textquotedblleft Just the temperature,\textquotedblright{} the assistant can stop speaking and keep the lookup running. Once the result arrives, it can simply say \textquotedblleft Eighteen degrees.\textquotedblright{}

\subsection{Joint Autoregressive and Block Diffusion Training}

\label{sec:live-joint-training}

\textbf{Dual-stream training.} To jointly train the drafting and verification capabilities of the Thinker, we construct two position-aligned input sequences for each training sample, referred to as the \textit{Clean Stream} and the \textit{Noisy Stream}. Both streams share model parameters, audio features, and positional encodings, enabling joint optimization of next-token prediction and masked token reconstruction within a single forward pass.

The Clean Stream preserves the original input sequence and employs causal attention to predict the next token while providing historical context for the Noisy Stream. The Noisy Stream applies block-wise corruption to the target response and adopts an attention mechanism that is bidirectional within blocks and causal across blocks. Specifically, each position can attend to all corrupted input tokens within its current block, as well as the historical context from the Clean Stream preceding the current block. This visibility constraint allows the model to exploit intra-block bidirectional context to reconstruct masked tokens in parallel while preventing target information leakage from the Clean Stream.

\textbf{Left-to-right suffix masking.} To simulate the progressive expansion of the confirmed prefix during inference, we adopt a left-to-right suffix masking strategy (L2R Masking) in the Noisy Stream. Specifically, we partition each assistant response into diffusion blocks starting from the beginning of the response. Let $n$ denote the length of the last contiguous span of supervisable text tokens within a block. For $n>0$, we uniformly sample a suffix length $m$ from $\{1,\ldots,n\}$, retain the first $n-m$ tokens of the span, and replace the remaining $m$ tokens with mask tokens.

For a complete block containing $B$ valid target tokens, $m=B$ corresponds to the fully masked initial state of block diffusion decoding, whereas $m=B-1$ corresponds to the drafting state in self-speculative decoding where the first token is already known. The remaining masking lengths cover intermediate states in which the confirmed prefix progressively expands over multiple denoising iterations.

\textbf{Joint training objective.} We compute the autoregressive loss $\mathcal{L}_{\mathrm{AR}}$ on the Clean Stream and the block diffusion loss $\mathcal{L}_{\mathrm{BD}}$ exclusively at masked text positions in the Noisy Stream. Both cross-entropy losses are independently normalized by their respective numbers of valid target tokens. Omitting the auxiliary MoE routing loss, the overall language modeling objective is formulated as
\begin{equation}
    \mathcal{L}_{\mathrm{LM}}
    =
    \mathcal{L}_{\mathrm{AR}}
    +
    0.3\,\mathcal{L}_{\mathrm{BD}}.
    \label{eq:live-joint-loss}
\end{equation}

\textbf{Training stages and block sizes.} During the fourth stage of Thinker pre-training, we initialize the model from an AR checkpoint and perform joint training with a block size of $B=8$. In the post-training stage, we inherit all pre-trained weights, including the parameters of the right-looking convolution branches in BiKDA, and retain the same block size and joint training objective across all assistant turns. Both stages employ uniformly weighted cross-entropy over all valid target tokens in the BD pathway.

\textbf{Left-to-right loss reweighting.} Since self-speculative decoding accepts only the longest contiguous prefix matching the AR greedy predictions, an early prediction error prevents all subsequent draft tokens from being accepted. Motivated by this property, we introduce an optional left-to-right loss reweighting strategy to increase the expected acceptance length and the number of tokens generated per forward pass (TPF).

Let $m$ denote the draft length and $K$ the number of accepted draft tokens. Given the same context, let $\hat{x}_{1:k}$ and $x^{\mathrm{AR}}_{1:k}$ denote the first $k$ tokens of the draft sequence and the AR greedy sequence, respectively. The expected acceptance length can be expressed as
\begin{equation}
    \mathbb{E}[K]
    =
    \sum_{k=1}^{m} \Pr(K \geq k)
    =
    \sum_{k=1}^{m}
    \Pr\!\left(
        \hat{x}_{1:k} = x^{\mathrm{AR}}_{1:k}
    \right).
    \label{eq:live-acceptance}
\end{equation}
This formulation highlights the importance of accurate predictions at earlier positions, as each prediction contributes to the acceptance of all longer prefixes.

During training, we approximate the first divergence between the draft and the AR greedy sequence using the first position at which the BD greedy prediction differs from the ground-truth label. We index the masked suffix from left to right by $r=0,\ldots,m-1$ and denote the first incorrectly predicted position by $j$, setting $j=m$ if all predictions are correct. To emphasize earlier positions and the first prediction error, we define the unnormalized weight $u_r$ and the final position-wise weight $w_r$ as
\begin{align}
    u_r &=
    e^{-r/8}
    \begin{cases}
        1,            & r < j, \\
        1.5,          & r = j, \\
        e^{-(r-j)/2}, & r > j,
    \end{cases}
    \label{eq:live-l2r-unnormalized}
    \\[6pt]
    w_r &=
    \frac{1}{2}
    \left(
        1 + \frac{m\,u_r}{\sum_{s=0}^{m-1}u_s}
    \right).
    \label{eq:live-l2r-weights}
\end{align}
The resulting weights are applied to the token-wise cross-entropy loss in the BD pathway before normalization by the total number of valid target tokens. This weighting scheme ensures that $\sum_{r=0}^{m-1}w_r=m$ and $w_r\geq 0.5$ for each masked suffix, preserving the total weight while maintaining supervision over later positions.

\subsection{Training Infrastructure}

We build our distributed training pipeline on VeOmni~\citep{ma2025veomni}, which supports multimodal training and flexible parallelization strategies for both the Thinker and Talker. To accommodate the substantial variation in sequence lengths across training samples, we employ online data packing during pre-training and offline data packing during supervised fine-tuning (SFT). Specifically, multiple shorter samples are concatenated into fixed-length sequences to reduce padding overhead and improve effective token throughput. For reinforcement learning, we leverage ASystem~\citep{asystem} to support large-scale distributed training.
\section{Thinker Pre-Training}
\subsection{Training Recipe}

Our Thinker pre-training pipeline consists of four stages, designed to progressively enhance model capabilities from audio-language alignment and multimodal knowledge acquisition to long-context understanding and efficient self-speculative decoding. The overall training configuration and objectives of each stage are summarized in Table~\ref{tab:foundational-stages}.

\begin{table}[htbp]
\centering
\small
\caption{Overview of the four stages of Thinker pre-training, including training objectives, data composition, token scale, maximum sequence length, and trainable components.}
\label{tab:foundational-stages}
\renewcommand{\arraystretch}{1.15}
\setlength{\tabcolsep}{5pt}
\resizebox{\linewidth}{!}{
\begin{tabular}{@{}lcccc@{}}
\toprule
\textbf{Stage}
& \textbf{S0}
& \textbf{S1}
& \textbf{S2}
& \textbf{S3} \\
\midrule
\textbf{Objective}
& \makecell{Audio-Language\\Alignment}
& \makecell{Multimodal\\Pre-Training}
& \makecell{Long-Context\\Pre-Training}
& \makecell{Self-Speculative\\Decoding} \\
\midrule
\textbf{Data}
& ASR
& \makecell{ASR, SpeechQA, AudioQA,\\
Audio Captioning, S2TT,\\
Paralinguistic, Pure Text}
& \makecell{S1 Mixture with More\\Long-Form Audio}
& \makecell{-} \\
\midrule
\textbf{Tokens} & 10B & 450B & 100B & 100B \\
\textbf{Sequence Length} & 8,192 & 8,192 & 32,768 & 32,768 \\
\textbf{Trainable Components} & Projector & All & All & All \\
\bottomrule
\end{tabular}
}
\vspace{10pt}
\end{table}

\noindent
\textbf{Stage 0: Audio-Language Alignment.}
In the initial pre-training stage, the large language model (LLM) component of LLaDA3.0-Live is initialized with the parameters of the Ling3.0~\citep{ling3} base model, while the audio encoder is initialized with AuT~\citep{xu2025qwen3omni}. Specifically, Stage 0 (S0) focuses on enhancing the alignment between the audio encoder and the language model. We freeze both components and train only the audio projector on approximately 10B tokens of high-quality Automatic Speech Recognition (ASR) data. The projector learns to map acoustic representations into the input space of the LLM, establishing a solid foundation for cross-modal understanding prior to full-parameter training.

\noindent
\textbf{Stage 1: Multimodal Pre-Training.}
After the initial alignment, Stage 1 (S1) transitions into full-parameter multimodal pre-training. In this stage, we unfreeze all model components, including the audio encoder, the modality projector, and the LLM, to conduct joint end-to-end training. To bolster the perceptual and knowledge-based capabilities of the model, this phase incorporates more fine-grained datasets, spanning SpeechQA, AudioQA, Audio Captioning, Speech-to-Text Translation (S2TT), and paralinguistic data. Furthermore, text-only data is integrated into the training mixture to preserve the linguistic proficiency of the LLM. Overall, S1 utilizes a large-scale dataset comprising approximately 450 billion tokens, including 300B text tokens and 150B audio tokens.

\noindent
\textbf{Stage 2: Long-Context Pre-Training.}
During Stage 2 (S2), the maximum context length is extended from 8,192 to 32,768 tokens, accompanied by a higher proportion of long-form audio tasks in the training mixture. This stage comprises approximately 100B training tokens and enables LLaDA3.0-Live to effectively process and analyze extended audio sequences and dialogue histories, which is essential for downstream applications including long-form audio comprehension and full-duplex interaction.

\noindent
\textbf{Stage 3: Pre-Training for Self-Speculative Decoding.}
In the final pre-training stage (S3), we extend the autoregressive (AR) Thinker obtained from S2 to support self-speculative decoding through joint AR and block diffusion (BD) training. We maintain the maximum context length of 32,768 tokens and introduce a diffusion block size of $B=8$. This stage comprises approximately 100B additional training tokens, equally distributed between audio-text and text-only examples.

Following the dual-stream training framework described in Section~\ref{sec:live-joint-training}, we jointly optimize next-token prediction on the Clean Stream and masked suffix reconstruction on the Noisy Stream. Both streams share the language model backbone, output head, and audio representations. Through this joint optimization, the Thinker learns to generate multiple draft tokens in parallel while preserving its autoregressive modeling capability, enabling efficient self-speculative decoding without introducing a separate draft model.

\subsection{Training Data}

\textbf{ASR Data.} We curated a large-scale multilingual (CN/EN) speech recognition dataset, refined through a multi-stage audio processing pipeline. By employing Voice Activity Detection (VAD) and Signal-to-Noise Ratio (SNR) filtering techniques, we eliminated silent segments and samples with high background noise.

\textbf{Audio Caption Data.} To enhance general acoustic perception capabilities, we compiled a large-scale audio captioning dataset. Utilizing advanced multimodal language models~\citep{qwen38omni} for recaptioning, we transformed brief metadata tags into more detailed and natural descriptions of acoustic scenes and sound events.

\textbf{SpeechQA Data.} Sourced from diverse spoken dialogues, podcasts, and lectures, this data supports end-to-end spoken question answering and knowledge acquisition. We designed a specialized data synthesis pipeline that leverages LLMs to generate complex instruction-response pairs based on ASR transcripts and existing NLP QA datasets. This data focuses on spoken content extraction, long-form speech summarization, and logical reasoning tasks, with automated scoring applied to filter out hallucinations and low-quality pairs.

\textbf{AudioQA Data.} Focusing on non-speech acoustic events, we constructed an audio-centric QA dataset derived from web-sourced resources. By combining fine-grained event timestamps with LLM prompt engineering, we automatically generated and verified multi-dimensional QA pairs regarding temporal relationships of sound events, sound source counting, and acoustic environment inference, thereby strengthening fine-grained auditory perception and reasoning capabilities.

\textbf{Speech-to-Text Translation (S2TT) Data.} We built a cross-lingual speech translation corpus using a coarse-to-fine processing pipeline. Integrating open-source translation datasets with bilingual web video audio, this data is refined via cross-modal semantic alignment scoring and LLM-based post-editing to achieve high-quality end-to-end cross-lingual alignment. Additionally, we incorporated translation data across various Chinese dialects.

\textbf{Paralinguistic Data.} Utilizing web-sourced corpora for emotion recognition and speaker verification, we curated a specialized dataset to capture fine-grained vocal cues beyond textual content. Labels covering speaker identity, emotional state, age, gender, and prosodic features were refined through confidence filtering and uniformly converted into natural language descriptions, providing a foundation for empathetic and context-aware duplex interaction.

\textbf{Text Data.} High-quality text-only data sourced from corpora such as Ling3.0~\citep{ling3} is integrated into the training mix. Covering general knowledge, multi-turn dialogues, code, and mathematical reasoning, this data serves to preserve the robust linguistic and reasoning foundation of the LLM.

\section{Thinker Post-Training}

\subsection{Training Recipe}

Our post-training pipeline is a three-stage process designed to refine instruction-following capabilities and incorporate duplex dialogue alongside task delegation. The specific data and methods utilized in each stage are detailed in the subsequent sections.

\textbf{General Supervised Fine-Tuning (SFT).} The first stage is dedicated to imparting instruction-following capabilities, strengthening audio comprehension, and bridging the gap between pre-trained representations and downstream task requirements.

\textbf{Full-Duplex Interaction SFT.} In the second stage, we incorporate full-duplex dialogue and task delegation data to equip the model with real-time streaming interaction capabilities. To mitigate the degradation in audio understanding caused by using a non-streaming encoder in streaming scenarios, we also convert half of the non-streaming audio understanding data into a streaming format during this stage.

\textbf{Reinforcement Learning (RL).} In the final stage, we apply large-scale RL to further optimize interaction and delegation policies. We sample interaction trajectories from the current policy and evaluate them using task-specific rewards. For full-duplex interaction, we focus on response latency, turn-taking accuracy, and response quality. For task delegation, we optimize the accuracy of delegation decisions, the effectiveness of task execution, and the quality of final responses. Jointly optimizing these objectives further improves responsiveness, interaction robustness, and task completion in dynamic conversational settings.

\subsection{SFT Data} 

For general SFT, we combine text-only examples from the Ling3.0~\citep{ling3} SFT dataset with the highest-quality speech samples from our pre-training corpus. In the second SFT stage, we introduce two additional types of training data.

\textbf{Full-Duplex Audio Data.} We combine real conversations with synthetic interactions to teach the model when to continue listening, when to respond, and when to stop speaking. We select real conversations based on speech clarity, conversational coherence, naturalness of delivery, and diversity of interaction patterns. To capture the timing of natural turn-taking, we preserve pauses, hesitations, backchannels, self-corrections, and overlapping speech wherever possible. To cover scenarios underrepresented in real conversations, we synthesize interactions in which the user pauses briefly mid-turn, interrupts the assistant, or speaks to someone else. We also simulate interference from background speech. These examples require the model to use conversational context to distinguish a brief pause from the end of a turn, recognize attempts to interrupt, and determine whether speech is directed at the assistant.

\textbf{Task Delegation Data.} We use multi-agent role-playing to generate multi-turn dialogue trajectories involving a user, a frontend assistant, and a backend executor. The tasks span information retrieval, itinerary planning, graphical user interface (GUI) interaction, reminder scheduling, and scientific computing. Based on user intent and task complexity, the assistant decides whether to answer directly, ask for clarification, or delegate the task to the executor. After delegating a task, the assistant continues the conversation while the executor runs the task asynchronously. When the results become available, the assistant uses the dialogue context to decide when and how to present them to the user. We also simulate user interruptions, changes to the original request, delayed results, and execution failures. These trajectories train the model to track changes in user intent and task status and to adjust its execution strategy accordingly.

\subsection{RL Data}

During reinforcement learning (RL), we construct training data primarily for full-duplex interaction and task delegation. Building on the SFT data described above, we prioritize examples that pose greater decision-making challenges, particularly those that require a nuanced understanding of user intent and dynamic policy adjustments based on conversational context.

\textbf{Full-Duplex Interaction Data.}
We focus on examples with ambiguous turn boundaries and complex interaction patterns, including pauses of varying durations, overlapping speech reflecting different conversational intents, and varying levels of interference from background speech. For each example, we retain the dialogue history, user-side audio, and timing information of key interaction events to support online sampling of interaction trajectories. These examples help the model better balance responsiveness and interaction accuracy, reducing premature responses, unintended interruptions, and unnecessary termination of ongoing responses.

\textbf{Task Delegation Data.}
We focus on examples where the need for delegation is ambiguous or user intent evolves during task execution. We construct user requests that vary in task complexity, information completeness, and reliance on external capabilities to improve decisions about whether and when to delegate, reducing both unnecessary and missed delegations. We also select interaction trajectories that require the model to consider both multi-turn dialogue history and backend execution status when making decisions, further improving task management and the quality of task outcomes in dynamic environments.

\section{Talker}
\subsection{Training Recipe}
The training procedure of Talker consists of three stages: pre-training on large-scale data for streaming synthesis, mid-training for controllable and long-form generation, and post-training on curated data for natural interaction.

\textbf{Stage 0: Pre-Training.} Starting from Qwen3-TTS-12Hz-1.7B-Base~\citep{hu2026qwen3tts}, the Talker is trained on approximately 5 million hours of cleaned, quality-filtered Chinese and English speech. To reduce redundant computation in RVQ decoding, we adopt the Codebook Multi-Token Prediction (MTP) architecture following Drama 3~\citep{han2026fish}. Specifically, we refactor the iteratively reused 5-layer Code Predictor into 4 shared layers executed once per frame, followed by 15 codebook-specific MTP layers that sequentially decode the residual codebooks along the layer depth to eliminate repeated forward passes. To mitigate fine-grained acoustic loss from limited intra-frame context, each MTP layer replaces per-frame attention with cross-frame causal attention.

\textbf{Stage 1: Mid-Training.} We then proceed to mid-training on approximately 10,000 hours of speech annotated with instructions, dialects, and paralinguistic attributes, strengthening the corresponding capabilities. The supported controllable attributes are summarized in Table~\ref{tab:talker-control-attributes}. Meanwhile, an additional 1,000 hours of long-form speech is included to support streaming generation over extremely long durations without degradation in pronunciation accuracy, timbre consistency, and prosodic fluency. 

\begin{table}[htbp]
\centering
\small
\caption{Supported controllable attributes of Talker.}
\label{tab:talker-control-attributes}
\renewcommand{\tabularxcolumn}[1]{m{#1}}
\begin{tabularx}{1.0\linewidth}{
    @{}>{\centering\arraybackslash}m{0.20\linewidth}
    >{\centering\arraybackslash}X@{}
}
\toprule
\textbf{Attribute} & \textbf{Supported Values} \\
\midrule
\textbf{Acoustic attributes}
& intonation, loudness, speaking rate \\
\midrule
\textbf{Emotions}
& neutral, angry, aggrieved, comforting,
  coy, fearful, joyful, sad \\
\midrule
\textbf{Paralinguistic features}
& awkward laughter, burping, coughing, inhalation, laughter, pausing, sighing, sobbing, sneezing, throat clearing, vocal prolongation \\
\midrule
\textbf{Dialects}
& Cantonese, Changsha dialect, Jianghuai Mandarin, Jiaoliao Mandarin, Jilu Mandarin, Northeastern Mandarin, Southern Min, Southwestern Mandarin, Wu Chinese \\
\bottomrule
\end{tabularx}
\end{table}

\textbf{Stage 2: Post-Training.} To further improve the naturalness of assistant speech in full-duplex dialogue, the post-training is performed on roughly 100 hours of high-quality and emotionally expressive target-speaker recordings. During speaker adaptation, we also aim to preserve fine-grained controllability in natural dialogue, and therefore supplement these recordings with speaker-specific instruction data covering prosody, emotion, and paralinguistic expression.
\subsection{Training Data}
The training data for Talker comprise large-scale speech corpora, instruction-annotated speech, and high-quality target-speaker recordings, with their composition and scale across training stages summarized in Table~\ref{tab:talker-training-stages}.

\begin{table}[h]
\centering
\small
\caption{Overview of data composition and scale across Talker training stages.}
\label{tab:talker-training-stages}
\renewcommand{\arraystretch}{1.2}
\resizebox{\linewidth}{!}{
\begin{tabular}{cccc}
\toprule
\textbf{Stage}
& \makecell[c]{\textbf{S0: Pre-Training}}
& \makecell[c]{\textbf{S1: Mid-Training}}
& \makecell[c]{\textbf{S2: Post-Training}} \\
\midrule
\textbf{Composition}
& \makecell[c]{Speech from audiobooks and YouTube}
& \makecell[c]{Instruction-annotated speech\\Dialectal and long-form speech}
& \makecell[c]{High-quality target-speaker speech} \\
\midrule
\textbf{Scale (hours)}
& $\sim 5{,}000{,}000$
& $\sim 11{,}000$
& $\sim 100$ \\
\bottomrule
\end{tabular}
}
\end{table}

\textbf{Data Processing.} Standard speech preprocessing can yield semantically incomplete or overly fragmented clips, as well as audio–text pairs with prosodic misalignment. Models trained on such data may insert pauses at unnatural points during inference and struggle to maintain coherent rhythm and intonation over longer utterances. We address these issues at three stages of the data processing pipeline. First, FireRedVAD~\citep{xu2026fireredasr2s} is used for voice activity detection (VAD) to obtain better segment boundaries, thereby avoiding cutting utterances in the middle. Second, forced alignment is employed to locate acoustic pauses, and punctuation in the transcripts is aligned with the detected pauses. Finally, consecutive segments from the same speaker are merged into longer utterances to further improve semantic integrity and increase the proportion of long-form speech.

\textbf{Instruction Annotation.} We extract word-level timestamps and active speech duration with Qwen3-ForcedAligner~\citep{shi2026qwen3asr} to compute speaking rate. The mean fundamental frequency ($F_0$) is estimated with FCPE~\citep{luo2025fcpe} as a measure of pitch, and the loudness is computed directly from the audio. Speaker age, gender, and emotion are annotated with Qwen3.5-Omni-Plus~\citep{alibabacloud2026qwen35omniplus}.

\definecolor{tbarc}{HTML}{F5F9FF}
\definecolor{tbdiff}{HTML}{FFF8F3}

\section{Evaluation}
\label{sec:live_experiments}

We evaluate LLaDA3.0-Live on general capabilities and spoken interaction.
General capabilities cover text-centric tasks, audio question answering, and
speech recognition. Interaction covers speech synthesis, turn-taking, and
task delegation.

\subsection{Evaluation Setup}
\label{sec:live_setup}

\subsubsection{Baselines}
\label{sec:live_baselines}

We compare LLaDA3.0-Live with open-source and proprietary models spanning
standard audio/omni architectures, duplex voice models, and commercial
realtime systems:

\begin{itemize}[leftmargin=16pt]
    \item \textbf{Standard audio and omni models.}
    Open-source models include MiMo-Audio~\citep{mimoaudio},
    Step-Audio2-mini~\citep{stepaudio2}, MiniCPM-o~4.5~\citep{cui2026minicpm},
    Ming3.0-Audio-Tiny~\citep{ming3audio}, and Qwen3-Omni~\citep{xu2025qwen3omni};
    proprietary baselines include Qwen3.5-Omni-Plus~\citep{alibabacloud2026qwen35omniplus}.
    These models serve as baselines across general audio/text understanding,
    speech recognition, and speech synthesis.

    \item \textbf{Open-source duplex models.}
    Conversational duplex models include NemotronLabs-VoiceChat~\citep{balam2026nemotronlabs},
    Realtime-Venus-Audio~\citep{group2026realtime}, Freeze-Omni~\citep{wang2024freeze},
    Moshi~\citep{defossez2024moshi}, FLM-Audio~\citep{yao2025flm},     PersonaPlex~\citep{roy2026personaplex}, and AmphionLive~\citep{li2026amphionlive}. For task delegation, we further
    include DuplexAgent-RSI~\citep{shen2026duplexagent},
    Gander~\citep{ji2026multimodal}, Duopra~\citep{chen2026duopra} with
    Qwen3-8B~\citep{yang2025qwen3} or DeepSeek4.1-Flash~\citep{xu2026deepseek}.

    \item \textbf{Proprietary realtime and voice systems.}
    These comprise the Gemini Live series (Gemini2.5-Live, Gemini3.1-Flash-Live-Preview, and Gemini3.8-Live)~\citep{gemini25flashlive,gemini31flashlive,gemini38live},
    the OpenAI Realtime and Live series (GPT-4o-Realtime~\citep{gpt4orealtime},
    GPT-Realtime~\citep{gptrealtime}, GPT-Realtime-2~\citep{openai2026gptrealtime2},
    GPT-Realtime-2.1-mini~\citep{gptrealtime21mini}, and GPT-Live~\citep{gptlive}),
    as well as Qwen-Audio-3.0-Realtime, Qwen-Audio-3.1-Realtime,
    Grok-Voice~\citep{grokvoice}, Grok-Voice-Think-Fast~1.0,
    Moss-Live~\citep{moss}, Ultravox~v0.7~\citep{ultravox}, and DuplexCascade~\citep{yang2026duplexcascade}.
\end{itemize}

\begin{table}[!tb]
\centering
\renewcommand{\arraystretch}{1.1}
\setlength{\tabcolsep}{3.0pt}
\caption{Comparison of \textbf{LLaDA3.0-Live} and baseline models on audio and text benchmarks. \colorbox{tbdiff}{\scriptsize Orange} indicates standard audio/omni models and \colorbox{tbarc}{\scriptsize blue} indicates duplex models. CoVoST2 scores are in BLEU. Higher is better on all tasks. Dashes indicate missing results.}
\label{table:audio_text}
\resizebox{\linewidth}{!}{%
\begin{tabular}{l *{4}{>{\columncolor{tbdiff}}c} *{4}{>{\columncolor{tbarc}}c}}
\toprule
& \multicolumn{4}{c}{\cellcolor{tbdiff}\textbf{Standard Audio/Omni Models}}
& \multicolumn{4}{c}{\cellcolor{tbarc}\textbf{Duplex Models}} \\
\cmidrule(lr){2-5} \cmidrule(lr){6-9}
\textbf{Benchmark}
& \makecell{\textbf{MiMo-}\\\textbf{Audio}}
& \makecell{\textbf{Step-Audio2}\\\textbf{-mini}}
& \makecell{\textbf{MiniCPM}\\\textbf{-o 4.5}}
& \makecell{\textbf{Ming3.0-}\\\textbf{Audio-Tiny}}
& \makecell{\textbf{NemotronLabs-}\\\textbf{VoiceChat}}
& \makecell{\textbf{Realtime-}\\\textbf{Venus-Audio}}
& \makecell{\textbf{AmphionLive}\\\textbf{9B}}
& \makecell{\textbf{LLaDA3.0-Live}\\\textbf{(Ours)}} \\
\midrule
Architecture & Dense & Dense & Dense & MoE & Dense & Dense & Dense & MoE \\
\# Params (Total/Active) & 7B & 7B & 9B & 7.9B / 1.3B & 9B & 9B & 9B & 7.9B / 1.3B \\
\midrule
\multicolumn{9}{l}{\textbf{General Audio Understanding}} \\
\midrule
MMAU & 74.90 & 73.20 & 76.90 & 76.30 & 26.30 & 78.00 & 63.60 & 78.90 \\
MMAU-Pro & 53.40 & 47.90 & 59.90 & 56.50 & 34.03 & 63.20 & 47.34 & 57.77 \\
MMAR & 63.60 & 55.80 & 65.30 & 67.90 & 13.80 & 65.60 & 49.50 & 64.60 \\
MMSU & 61.70 & 56.80 & 65.80 & 70.50 & 46.10 & 66.80 & 55.66 & 68.68 \\
BBA & 73.50 & 49.90 & 84.70 & 99.20 & 41.30 & 67.10 & 51.90 & 98.10 \\
\midrule
\multicolumn{9}{l}{\textbf{Speech-to-Text Translation (BLEU)}} \\
\midrule
CoVoST2$_{\mathrm{en}\rightarrow\mathrm{zh}}$ & 36.44 & 45.94 & 42.68 & 41.64 & 11.74 & 38.13 & 27.93 & 41.23 \\
CoVoST2$_{\mathrm{zh}\rightarrow\mathrm{en}}$ & 20.40 & 25.90 & 24.90 & 25.36 & 0.03 & 25.52 & 14.39 & 26.24 \\
\midrule
\multicolumn{9}{l}{\textbf{Music \& Long-form Audio Tasks}} \\
\midrule
MuChoMusic & 51.68 & 45.47 & 53.69 & 58.59 & 3.81 & 17.80 & 30.64 & 57.58 \\
AudioMarathon & 57.93 & 60.70 & 65.85 & 64.51 & 29.68 & 62.25 & 47.33 & 63.80 \\
\midrule
\multicolumn{9}{l}{\textbf{Spoken Interaction}} \\
\midrule
URO-Bench-Pro & 66.40 & 77.52 & 80.07 & 76.19 & 45.12 & 68.95 & 72.42 & 77.17 \\
VoiceBench & 68.33 & 63.93 & 76.19 & 69.15 & 52.36 & 70.31 & 67.24 & 69.37 \\
\midrule
\multicolumn{9}{l}{\textbf{Text-centric Tasks}} \\
\midrule
MMLU-Pro & 48.34 & 39.53 & 59.41 & 55.47 & 38.48 & 60.21 & 58.33 & 50.00 \\
SuperGPQA & 21.96 & 23.46 & 36.94 & 30.58 & 16.96 & 36.62 & 32.96 & 29.06 \\
AGIEval & 35.05 & 43.68 & 41.21 & 56.92 & 37.90 & 37.82 & 55.38 & 56.30 \\
CEval & 63.37 & 74.67 & 77.12 & 73.06 & 51.41 & 76.52 & 76.60 & 69.09 \\
CMMLU & 68.35 & 74.64 & 78.91 & 73.80 & 50.94 & 78.46 & 78.40 & 74.77 \\
MATH-500 & 62.20 & 46.40 & 79.40 & 86.00 & 6.80 & 79.20 & 65.80 & 79.80 \\
OlympiadBench & 25.93 & 13.04 & 37.78 & 56.17 & 1.78 & 35.85 & 32.89 & 45.78 \\
OmniMath & 15.00 & 9.70 & 22.80 & 33.90 & 3.00 & 20.70 & 17.20 & 25.90 \\
AIME-25 & 5.00 & 0.78 & 17.86 & 37.71 & 0.16 & 15.31 & 16.20 & 33.33 \\
BBH & 72.88 & 59.52 & 86.68 & 79.52 & 36.21 & 87.25 & 83.27 & 80.50 \\
KorBench & 44.40 & 33.20 & 48.88 & 47.20 & 3.44 & 42.08 & 33.68 & 51.60 \\
BIRD-SQL & 18.87 & 15.58 & 33.96 & 35.72 & 0.33 & 32.82 & 30.12 & 36.64 \\
CruxEval & 49.81 & 26.63 & 65.06 & 67.06 & 7.81 & 64.69 & 59.25 & 67.12 \\
HumanEval+ & 51.83 & 39.02 & 36.59 & 78.05 & 0.00 & 30.49 & 62.20 &73.17 \\
MBPP+ & 52.91 & 63.49 & 68.25 & 76.46 & 2.65 & 70.37 & 65.61 & 72.49 \\
MultiPL-E & 36.65 & 0.39 & 27.85 & 65.11 & 0.03 & 14.21 & 48.90 & 64.21 \\
\bottomrule
\end{tabular}}
\end{table}

\begin{table}[!tb]
\centering
\renewcommand{\arraystretch}{1.1}
\setlength{\tabcolsep}{3.0pt}
\caption{Automatic speech recognition (ASR) results for \textbf{LLaDA3.0-Live} and baseline models. We report character error rate (CER) for Chinese and word error rate (WER) for English. ContextASR also includes named entity word error rate (NE-WER) and named entity false negative rate (NE-FNR). All metrics are percentages ($\downarrow$). Dashes indicate missing results.}
\label{table:asr_main}
\resizebox{\linewidth}{!}{%
\begin{tabular}{l *{4}{>{\columncolor{tbdiff}}c} *{4}{>{\columncolor{tbarc}}c}}
\toprule
& \multicolumn{4}{c}{\cellcolor{tbdiff}\textbf{Standard Audio/Omni Models}}
& \multicolumn{4}{c}{\cellcolor{tbarc}\textbf{Duplex Models}} \\
\cmidrule(lr){2-5} \cmidrule(lr){6-9}
\textbf{Benchmark}
& \makecell{\textbf{MiMo-}\\\textbf{Audio}}
& \makecell{\textbf{Step-Audio2}\\\textbf{-mini}}
& \makecell{\textbf{MiniCPM}\\\textbf{-o 4.5}}
& \makecell{\textbf{Ming3.0-}\\\textbf{Audio-Tiny}}
& \makecell{\textbf{NemotronLabs-}\\\textbf{VoiceChat}}
& \makecell{\textbf{Realtime-}\\\textbf{Venus-Audio}}
& \makecell{\textbf{AmphionLive}\\\textbf{9B}}
& \makecell{\textbf{LLaDA3.0-Live}\\\textbf{(Ours)}} \\
\midrule
Architecture & Dense & Dense & Dense & MoE & Dense & Dense & Dense & MoE \\
\# Params (Total/Active) & 7B & 7B & 9B & 7.9B / 1.3B & 9B & 9B & 9B & 7.9B / 1.3B \\
\midrule
\multicolumn{9}{l}{\textbf{Chinese ASR (CER $\downarrow$)}} \\
\midrule
AISHELL-1 & 1.69 & 0.81 & 1.12 & 1.47 & 100.03 & 1.17 & 63.99 & 1.39 \\
AISHELL-2$_{\text{Android}}$ & 8.78 & 2.43 & 2.88 & 2.68 & 100.06 & 2.91 & 122.87 & 2.81 \\
AISHELL-2$_{\text{iOS}}$ & 3.01 & 2.40 & 2.77 & 2.60 & 100.08 & 2.81 & 121.38 & 2.70 \\
WenetSpeech$_{\text{meeting}}$ & 13.40 & 5.82 & 8.35 & 6.04 & 100.01 & 8.48 & 92.01 & 5.95 \\
WenetSpeech$_{\text{net}}$ & 35.01 & 5.23 & 6.04 & 5.14 & 100.02 & 6.87 & 91.50 & 5.58 \\
CommonVoice-15$_{\text{zh}}$ & 9.29 & 5.19 & 6.72 & 5.64 & 100.01 & 6.16 & 58.35 & 8.64 \\
FLEURS$_{\text{zh}}$ & 12.39 & 2.63 & 3.05 & 2.99 & 100.00 & 3.12 & 22.73 & 3.17 \\
\midrule

\multicolumn{9}{l}{\textbf{English ASR (WER $\downarrow$)}} \\
\midrule
LibriSpeech$_{\text{clean}}$ & 35.47 & 12.36 & 2.34 & 1.42 & 3.63 & 7.81 & 15.38 & 1.55 \\
LibriSpeech$_{\text{other}}$ & 39.00 & 14.93 & 4.40 & 3.06 & 8.27 & 10.86 & 23.20 & 3.43 \\
MLS$_{\text{en}}$ & 23.93 & 12.06 & 6.29 & 4.78 & 10.61 & 10.38 & 15.87 & 5.28 \\
CommonVoice-15$_{\text{en}}$ & 79.63 & 45.39 & 10.83 & 7.89 & 17.07 & 21.92 & 47.06 & 8.82 \\
FLEURS$_{\text{en}}$ & 32.78 & 16.22 & 3.98 & 3.30 & 10.74 & 9.54 & 15.19 & 3.95 \\
VoxPopuli$_{\text{en}}$ & 38.59 & 22.24 & 6.04 & 5.68 & 8.92 & 9.88 & 18.92 & 7.79 \\
\midrule
\multicolumn{9}{l}{\textbf{Chinese Dialect ASR (CER $\downarrow$)}} \\
\midrule
Anhui & 77.63 & 12.23 & 9.78 & 5.42 & 100.00 & 10.01 & 77.21 & 8.15 \\
Chongqing \& Sichuan & 19.41 & 6.13 & 10.73 & 4.46 & 100.03 & 10.72 & 151.03 & 16.19 \\
Northeastern Mandarin & 70.57 & 4.52 & 5.69 & 4.21 & 99.97 & 5.35 & 124.50 & 10.07 \\
Cantonese & 55.80 & 28.86 & 29.33 & 4.49 & 100.00 & 34.64 & 148.02 & 14.53 \\
Henan & 37.19 & 14.32 & 15.60 & 9.85 & 100.06 & 15.27 & 169.95 & 19.17 \\
Hubei & 55.85 & 18.94 & 28.21 & 10.34 & 100.08 & 29.90 & 195.43 & 26.75 \\
Hunan & 81.47 & 25.35 & 49.63 & 9.97 & 100.01 & 49.79 & 153.75 & 23.86 \\
Jiangsu & 125.78 & 12.86 & 19.68 & 11.44 & 100.00 & 20.05 & 106.67 & 16.82 \\
Hakka & 120.51 & 26.26 & 45.70 & 24.08 & 100.00 & 46.62 & 108.43 & 26.34 \\
Hokkien & 143.95 & 56.59 & 81.81 & 14.15 & 100.03 & 89.99 & 162.39 & 28.36 \\
Shaanxi & 82.99 & 7.91 & 7.41 & 5.81 & 100.00 & 7.12 & 61.60 & 7.30 \\
Shandong & 105.15 & 16.06 & 17.18 & 10.17 & 100.03 & 16.95 & 98.23 & 13.98 \\
Shanghainese & 122.67 & 35.69 & 58.47 & 12.49 & 100.02 & 63.90 & 176.44 & 21.37 \\
Tianjin & 41.80 & 25.52 & 19.33 & 16.18 & 100.15 & 21.58 & 200.35 & 36.20 \\
Yunnan & 64.06 & 27.46 & 28.38 & 11.28 & 100.06 & 37.70 & 117.73 & 18.54 \\
\midrule
\multicolumn{9}{l}{\textbf{Context ASR ($\downarrow$)}} \\
\midrule
$\mathrm{ContextASR}_{\text{WER}}$ & 145.22 & 12.00 & 11.83 & 2.12 & 67.79 & 37.16 & 7.21 & 2.22 \\
$\mathrm{ContextASR}_{\text{NE-WER}}$ & 139.50 & 37.91 & 17.25 & 6.27 & 81.06 & 54.57 & 11.53 & 5.95 \\
$\mathrm{ContextASR}_{\text{NE-FNR}}$ & 11.02 & 3.51 & 5.13 & 2.02 & 80.07 & 6.95 & 3.57 & 1.46 \\
$\mathrm{ContextASR}_{\text{CER, zh}}$ & 474.83 & 7.07 & 12.81 & 1.64 & 137.50 & 57.04 & 5.88 & 1.44 \\
\bottomrule
\end{tabular}}
\end{table}

\subsubsection{Benchmarks}
\label{sec:live_benchmarks}
      
We group the benchmarks into nine task categories. Sections~\ref{sec:live_general}
, ~\ref{sec:live_delegation}, and~\ref{sec:Speaking} report the corresponding evaluation results.

\begin{itemize}[leftmargin=16pt]
    \item \textbf{Text-centric Tasks.}
    MMLU-Pro~\citep{mmlupro}, SuperGPQA~\citep{supergpqa}, AGIEval~\citep{agieval},
    CEval ~\citep{ceval}, CMMLU~\citep{cmmlu}, MATH-500~\citep{math500},
    OlympiadBench~\citep{olympiadbench}, OmniMath~\citep{omnimath},
    AIME-25~\citep{aime2025}, BBH~\citep{bbh}, KorBench~\citep{korbench},
    BIRD-SQL~\citep{birdsql}, CruxEval~\citep{CruxEval}, HumanEval+,
    MBPP+~\citep{evalplus}, and \mbox{MultiPL-E}~\citep{multiple}.

    \item \textbf{General audio understanding.}
    MMAU~\citep{mmau}, MMAU-Pro~\citep{mmaupro}, MMAR~\citep{mmar},
    MMSU~\citep{mmsu}, and Big Bench Audio (BBA)~\citep{bba}.

    \item \textbf{Music and long-form audio understanding.}
    MuChoMusic~\citep{weck2024muchomusic} and AudioMarathon~\citep{he2025audiomarathon}.

    \item \textbf{Speech-to-text translation.}
    CoVoST2~\citep{covost2} in both English-to-Chinese and Chinese-to-English directions.

    \item \textbf{Automatic speech recognition.}
    AISHELL-1~\citep{aishell1}, AISHELL-2~\citep{aishell2}, WenetSpeech~\citep{wenetspeech},
    LibriSpeech~\citep{librispeech}, English MLS~\citep{mls},
    Chinese and English CommonVoice-15~\citep{commonvoice} and FLEURS~\citep{fleurs},
    English VoxPopuli~\citep{voxpopuli}, the internal Chinese dialect set~\citep{ming3audio},
    and ContextASR-Bench~\citep{contextasr}.

    \item \textbf{Spoken interaction.}
    URO-Bench-Pro~\citep{yan2025uro}
    and VoiceBench~\citep{chen2026voicebench}.

    \item \textbf{Text-to-speech.}
    Seed-TTS-Eval~\citep{anastassiou2024seedtts}, Long-TTS-Eval~\citep{wang2025mgmomni},
    and a 400-case internal robustness set covering numbers, monetary amounts,
    English abbreviations, proper names, rare Chinese characters, polyphonic
    Chinese characters, Chinese-English code-switching, and long texts.
    We further evaluate single- and multi-attribute vocal instruction following,
    dialect adherence, and streaming performance across four response-length
    groups ranging from short to long.

    \item \textbf{Duplex interaction.}
    The Artificial Analysis Intelligence Index for speech-to-speech
    conversational dynamics~\citep{aaindex} covers pauses, turn-taking,
    interruptions, and backchannels. We also measure response latency on
    Full-Duplex-Bench (FDB)~v1.0 and both stop and response latency
    on FDB~v1.5.

    \item \textbf{Task delegation.}
    Full-Duplex-Bench v3~\citep{lin2026full} and
    $\tau$-Voice~\citep{ray2026tau}.
\end{itemize}

\subsubsection{Evaluation Protocol}
\label{sec:live_protocol}

\paragraph{Standard public benchmarks.}
Public benchmarks for text-centric reasoning, audio question answering,
speech translation, automatic speech recognition (ASR), conversational
dynamics, and task delegation follow their standard protocols and
official metrics (e.g., accuracy, BLEU, CER/WER, DER/cpWER, and Pass@1).

\paragraph{Streaming speech synthesis evaluation.}
Prior works on full-duplex and omni-modal systems, including Moshi~\citep{defossez2024moshi}, LLaMA-Omni~\citep{fang2025llamaomni}, and Mini-Omni~\citep{xie2024miniomni}, focus exclusively on content accuracy and conversational behaviors at the end-to-end level while neglecting speech generation performance. Although certain studies (Qwen3-Omni~\citep{xu2025qwen3omni} and NEXUS-O~\citep{liu2025nexuso}) incorporate evaluations of speech generation, they merely rely on metrics such as character error rate (CER) and speaker similarity measured by benchmarks like Seed-TTS-Eval~\citep{anastassiou2024seedtts} and Long-TTS-Eval~\citep{wang2025mgmomni}. Besides, InstructTTSEval~\citep{huang2025instructtts} further assesses instruction-based controllability. However, when evaluating relative attributes such as pitch, speaking rate, and loudness, it scores the absolute values rather than the change relative to the speaker's neutral baseline.

Therefore, we propose a novel benchmark specifically across three primary dimensions: quality (robustness and naturalness), controllability (pitch, speaking rate, volume, emotion, nonverbal, and dialect), and streaming performance (latency and playback stability).

\begin{itemize}[leftmargin=16pt]
    \item \textbf{Quality.} We use Seed-TTS-Eval~\citep{anastassiou2024seedtts}, Long-TTS-Eval~\citep{wang2025mgmomni}, and an internal robustness test set. This internal set contains 400 test cases covering numbers, monetary amounts, English abbreviations, proper names, rare Chinese characters, polyphonic Chinese characters, Chinese-English code-switching, and long texts. We report character error rate (CER), word error rate (WER), and UTMOSv2~\citep{baba2024utmosv2} as an automatic naturalness score.

    \item \textbf{Controllability.} We introduce a pairwise comparative evaluation mechanism in which a model-based judge (Gemini2.5-Pro) compares the target sample against a reference generated under default settings to assess whether it adheres to the specified instruction. To validate the effectiveness of the judge, we construct a validation set annotated by human experts, on which the judge achieves an accuracy of 91.39\%. Moreover, Qwen3.8-Omni-Flash~\citep{qwen38omni} is employed as the evaluator for dialect control.

    \item \textbf{Streaming performance.}
    We measure the time to first frame (TTFF), real-time factor (RTF), and playback stability on four response-length groups, ranging from short to long. A sample is counted as unstable if playback breaks at chunk boundaries or if any stall exceeds one second, even when the average generation rate is sufficient for real-time playback.
\end{itemize}

\subsection{General Capabilities}
\label{sec:live_general}

\subsubsection{Text-centric Tasks}
\label{sec:live_text}
As shown in Table~\ref{table:audio_text}, LLaDA3.0-Live achieves strong text reasoning performance while supporting native full-duplex speech interaction, activating only 1.3B parameters per token compared to 9B for all other duplex models. It leads duplex models on 11 of 16 benchmarks, surpassing all dense baselines, including MiniCPM-o 4.5, on these tasks and ranking first overall on three and second on eight. Compared to the non-duplex Ming3.0-Audio-Tiny with the same 7.9B/1.3B MoE configuration, it outperforms it on five benchmarks and achieves comparable results on AGIEval and MultiPL-E.

LLaDA3.0-Live particularly excels in mathematics, logic, and coding, leading duplex models on all four mathematical and five coding benchmarks. It ranks first overall on KorBench, BIRD-SQL, and CruxEval, and surpasses the strongest duplex baselines by 9.93, 17.13, and 15.31 points on OlympiadBench, AIME-25, and MultiPL-E, respectively. Despite room for improvement on knowledge-intensive benchmarks such as MMLU-Pro, these results highlight its strong reasoning and coding capabilities with a compact active parameter budget.

\subsubsection{Audio Question Answering}
\label{sec:live_audioqa}

\noindent\textbf{Audio understanding and reasoning.}
LLaDA3.0-Live ranks first among the duplex models on eight of the eleven audio evaluations in Table~\ref{table:audio_text}, counting the two CoVoST2 directions separately. The largest margins over duplex baselines appear in spoken reasoning and music understanding: LLaDA3.0-Live scores 98.10 on BBA and 57.58 on MuChoMusic, outperforming the strongest duplex baseline on each task by 31.00 points (vs.\ 67.10 for Realtime-Venus-Audio) and 26.94 points (vs.\ 30.64 for AmphionLive 9B), respectively. These two scores also come within 1.10 and 1.01 points of Ming3.0-Audio-Tiny (99.20 and 58.59), the strongest standard model on both benchmarks, which shares the same 7.9B total and 1.3B active parameter scale.

Across all models in both groups, LLaDA3.0-Live achieves the highest score on MMAU (78.90, +2.60 over Ming3.0-Audio-Tiny). On MMAU-Pro, it also surpasses Ming3.0-Audio-Tiny by 1.27 points (57.77 vs.\ 56.50), though it trails Realtime-Venus-Audio by 5.43 points (63.20). Elsewhere against Realtime-Venus-Audio, LLaDA3.0-Live leads by 1.88 points on MMSU and 1.55 points on AudioMarathon, while trailing by 1.00 point on MMAR.

\noindent\textbf{Speech translation and spoken interaction.}
On CoVoST2, LLaDA3.0-Live leads the duplex group in both directions,
scoring 41.23 BLEU for English to Chinese and 26.24 BLEU for Chinese
to English. These scores improve upon Realtime-Venus-Audio by 3.10
and 0.72 BLEU, respectively. The Chinese-to-English score also exceeds
that of the best standard model, Step-Audio2-mini (25.90).
On URO-Bench-Pro, LLaDA3.0-Live leads the duplex group with 77.17,
4.75 points ahead of AmphionLive 9B. On VoiceBench, it ranks
second in the group, behind Realtime-Venus-Audio (69.37 vs.\ 70.31).

\subsubsection{Automatic Speech Recognition}
\label{sec:live_asr}

\noindent\textbf{English ASR.}
LLaDA3.0-Live achieves the lowest WER among the duplex models on all six English test sets in Table~\ref{table:asr_main}. On the clean and other splits of LibriSpeech, its WERs of 1.55\% and 3.43\% are less than half those of the strongest duplex baseline, NemotronLabs-VoiceChat (3.63\% and 8.27\%). On CommonVoice-15, LLaDA3.0-Live reduces WER by 8.25 percentage points relative to NemotronLabs-VoiceChat (8.82\% vs.\ 17.07\%). It also improves on the strongest dense standard model, MiniCPM-o 4.5, by 2.01 percentage points.

\noindent\textbf{Chinese ASR.}
LLaDA3.0-Live leads the duplex group on both AISHELL-2 test sets and both WenetSpeech test sets. On WenetSpeech meeting recordings, its CER of 5.95\% is 2.53 percentage points below that of Realtime-Venus-Audio and just 0.13 points above that of Step-Audio2-mini. On the Chinese split of CommonVoice-15, however, its CER is higher than that of Realtime-Venus-Audio (8.64\% vs.\ 6.16\%).

\noindent\textbf{Chinese dialects.}
On the internal dialect evaluation, LLaDA3.0-Live achieves the lowest CER among duplex models on 10 of 15 subsets. While trailing the non-duplex Ming3.0-Audio-Tiny, it outperforms all dense standard models on 8 of 15 subsets, with substantial margins over the strongest dense baseline, Step-Audio2-mini, on Hokkien (28.36\% vs.\ 56.59\%), Shanghainese (21.37\% vs.\ 35.69\%), and Cantonese (14.53\% vs.\ 28.86\%). Tianjin remains challenging, with a CER of 36.20\% compared with 21.58\% for Realtime-Venus-Audio.

\begin{figure}[!tb]
    \centering
    \includegraphics[width=\linewidth]
    {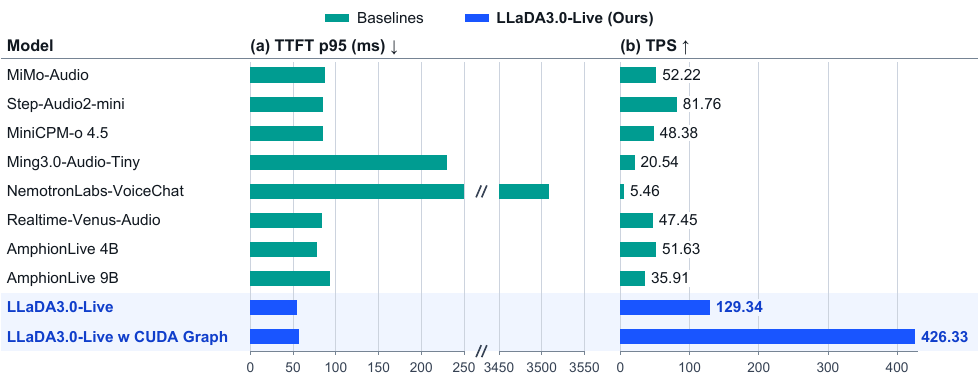}
    \caption{\textbf{Inference speed for spoken question answering.}
    (a) 95th-percentile time to first text token (TTFT)
    in milliseconds (lower is better).
    The axis skips the interval from 250 to 3,450\,ms.
    (b) End-to-end throughput in text tokens per second
    (TPS, higher is better).
    For a fair comparison, all models were benchmarked
    without SGLang.}
    \label{fig:llada_live_inference}
\end{figure}
\subsubsection{Inference efficiency.}
Figure~\ref{fig:llada_live_inference} compares
LLaDA3.0-Live with and without CUDA Graph against
eight baselines. We measured 360 requests per
configuration. We ran all eight baselines on the same
server equipped with four NVIDIA H20-3e GPUs.
Each baseline had exclusive use of one GPU and
processed requests sequentially in a single process,
with both the batch size and request concurrency
set to 1. For a fair comparison, all models were
evaluated without SGLang. We computed end-to-end
throughput by dividing the total number of generated
text tokens by the sum of the end-to-end request
durations.

Without CUDA Graph, LLaDA3.0-Live achieved the lowest
p95 TTFT across all configurations (54.97\,ms) and
a throughput of 129.34~TPS.
Enabling CUDA Graph further increased throughput
to 426.33~TPS, representing a $3.30\times$ speedup,
while increasing p95 TTFT by only 2.55\,ms to 57.52\,ms.
With CUDA Graph, LLaDA3.0-Live delivered $5.21\times$
the throughput of Step-Audio2-mini, the strongest
baseline in terms of throughput (81.76~TPS), while
maintaining a substantially lower p95 TTFT
(57.52 vs.\ 85.55\,ms).

\begin{table}[!tb]
\centering
\renewcommand{\arraystretch}{1.1}
\setlength\tabcolsep{5.0pt}
\caption{Speech synthesis quality. - means unsupported.}
\resizebox{\linewidth}{!}{%
\begin{tabular}{l c c c c c}
\toprule
\textbf{Model} 
    & \textbf{Streaming}
    & \makecell{\textbf{Seed-TTS-Eval}\\\textbf{CER/WER} $\downarrow$}
    & \makecell{\textbf{Robustness}\\\textbf{CER} $\downarrow$}
    & \makecell{\textbf{Naturalness}\\\textbf{UTMOSv2} $\uparrow$}
    & \makecell{\textbf{Long-TTS-Eval}\\\textbf{CER/WER} $\downarrow$} \\
\midrule
\multicolumn{6}{l}{\textbf{Closed-source Models}} \\
\midrule
GPT-Realtime-2      & Unknown & 2.80\% / 1.93\%          & 5.31\%   & 3.32         & - \\
Qwen3.5-Omni-Plus   & Unknown & 1.03\% / 1.31\% & 3.62\%   & 3.29         & 13.38\% / 19.76\% \\
\midrule
\multicolumn{6}{l}{\textbf{Open-source Models}} \\
\midrule
MiniCPM-o~4.5           & No & 1.25\% / 1.37\%     & 3.87\%       & 3.02         & 6.97\% / 12.99\% \\
Qwen3-Omni              & No & 1.40\% / 1.93\%      & 3.52\%       & 3.34         & 13.33\% / 18.32\% \\
NemotronLabs-VoiceChat  & No & - / 1.68\%& -  & 3.73& - \\
\rowcolor{tbarc}
\textbf{LLaDA3.0-Live (Ours)} & Yes & 1.10\% / 1.56\% & 1.67\% & 3.47      & 6.70\% / 5.33\% \\
\bottomrule
\end{tabular}}
\label{tab:talker-synthesis-quality}
\end{table}

\begin{table}[!tb]
\centering
\renewcommand{\arraystretch}{1.1}
\setlength\tabcolsep{5.0pt}
\caption{Speech instruction-following success rates. Higher is better for all scores.}
\resizebox{\linewidth}{!}{%
\begin{tabular}{l c c c c c c c}
\toprule
\textbf{Model} & \textbf{Streaming} & \textbf{Pitch} & \makecell{\textbf{Speaking}\\\textbf{Rate}} & \textbf{Loudness} & \textbf{Emotion} & \textbf{Nonverbal} & \textbf{Dialect} \\
\midrule
\multicolumn{8}{l}{\textbf{Closed-source Models}} \\
\midrule
GPT-Realtime-2            & Unknown & 98.00\%          & 97.33\%          & 99.33\% & 99.71\% & 77.64\%          & 28.20\% \\
Qwen3.5-Omni-Plus         & Unknown & 100.00\%& 93.33\%          & 98.00\%          & 98.00\%          & 56.00\%          & 18.42\% \\
\midrule
\multicolumn{8}{l}{\textbf{Open-source Models}} \\
\midrule
MiniCPM-o~4.5             & No      & 98.67\%          & 96.67\%          & 96.67\%          & 95.71\%          & 33.82\%          & 27.70\% \\
Qwen3-Omni                & No      & 80.00\%          & 58.67\%          & 67.33\%          & 89.14\%          & 28.18\%          & 19.60\% \\
\rowcolor{tbarc}
\textbf{LLaDA3.0-Live (Ours)} & Yes & 100.00\%& 100.00\%& 99.33\% & 100.00\%          & 83.82\% & 58.40\% \\
\bottomrule
\end{tabular}}
\label{tab:talker-instruction-following}
\end{table}

\begin{table}[!tb]
\centering
\renewcommand{\arraystretch}{1.1}
\setlength\tabcolsep{5.0pt}
\caption{Comparison of conversational dynamics performance on Artificial Analysis Intelligence Index Conversational Dynamics. Higher is better ($\uparrow$) for all metrics.}
\resizebox{\linewidth}{!}{%
\begin{tabular}{l c c c c c c}
\toprule
& & \multicolumn{5}{c}{\textbf{Artificial Analysis Intelligence Index Conversational Dynamics}} \\
\cmidrule(lr){3-7}

\textbf{Model} & \textbf{\# Params} & \makecell{\textbf{Pause}\\\textbf{Handling} $\uparrow$} & \makecell{\textbf{Turn}\\\textbf{Taking} $\uparrow$} & \makecell{\textbf{User Interruption}\\\textbf{Handling} $\uparrow$} & \makecell{\textbf{Backchannel}\\\textbf{Handling} $\uparrow$} & \textbf{Average} $\uparrow$ \\
\midrule

\multicolumn{7}{l}{\textbf{Closed-source Models}} \\
\midrule
Gemini3.1-Flash-Live-Preview & - & 0.93 & 0.97 & 0.14 & 0.92 & 0.743 \\
GPT-4o-Realtime               & - & 0.96 & 1.00 & 0.85 & 0.79 & 0.898 \\
GPT-Realtime-2.1-mini         & - & 0.93 & 1.00 & 0.98 & 0.77 & 0.917 \\
GPT-Realtime                 & - & 0.93 & 1.00 & 0.98 & 0.84 & 0.939 \\
Gemini3.8-Live               & - & 0.98 & 0.98 & 0.98 & 0.91 & 0.961 \\
GPT-Live                     & - & 0.98 & 0.98 & 0.96 & 0.97 & 0.973 \\
\midrule
\multicolumn{7}{l}{\textbf{Open-source Models}} \\
\midrule
NemotronLabs-VoiceChat           & 9B      & 0.18 & 0.71 & 0.29 & 0.93 & 0.529 \\
Freeze-Omni                  & 7B      & 0.99 & 0.33 & 0.35 & 0.68 & 0.587 \\
Moshi                        & 7B      & 0.83 & 0.68 & 0.63 & 0.30 & 0.610 \\
FLM-Audio                    & 7B      & 0.70 & 0.94 & 0.14 & 0.70 & 0.620 \\
PersonaPlex                  & 7B      & 0.91 & 0.92 & 0.94 & 0.88 & 0.910 \\
AmphionLive 4B           & 4B      & 0.70 & 0.96 & 0.86 & 0.96 & 0.868 \\
AmphionLive 9B           & 9B      & 0.71 & 0.98 & 0.88 & 0.93 & 0.872 \\
\rowcolor{tbarc}
\textbf{LLaDA3.0-Live (Ours)}   & 7.9B / 1.3B & 0.92 & 0.97 & 0.91 & 0.97 & 0.943 \\
\bottomrule
\end{tabular}}
\label{table:aa_conv_dynamics}
\end{table}

\subsection{Speaking}
\label{sec:Speaking}

\subsubsection{Speech Generation}
\label{sec:live_tts}

\noindent\textbf{Synthesis quality.}
With fully streaming synthesis, LLaDA3.0-Live achieves 1.10\% CER and
1.56\% WER on Seed-TTS-Eval (Table~\ref{tab:talker-synthesis-quality}).
On the 400-case robustness set, it more than halves the CER of the
strongest baseline, Qwen3-Omni (1.67\% vs.\ 3.52\%).
Its UTMOSv2 score of 3.47 ranks second to NemotronLabs-VoiceChat (3.73).

\begin{figure}[!tb]
    \centering
    \input{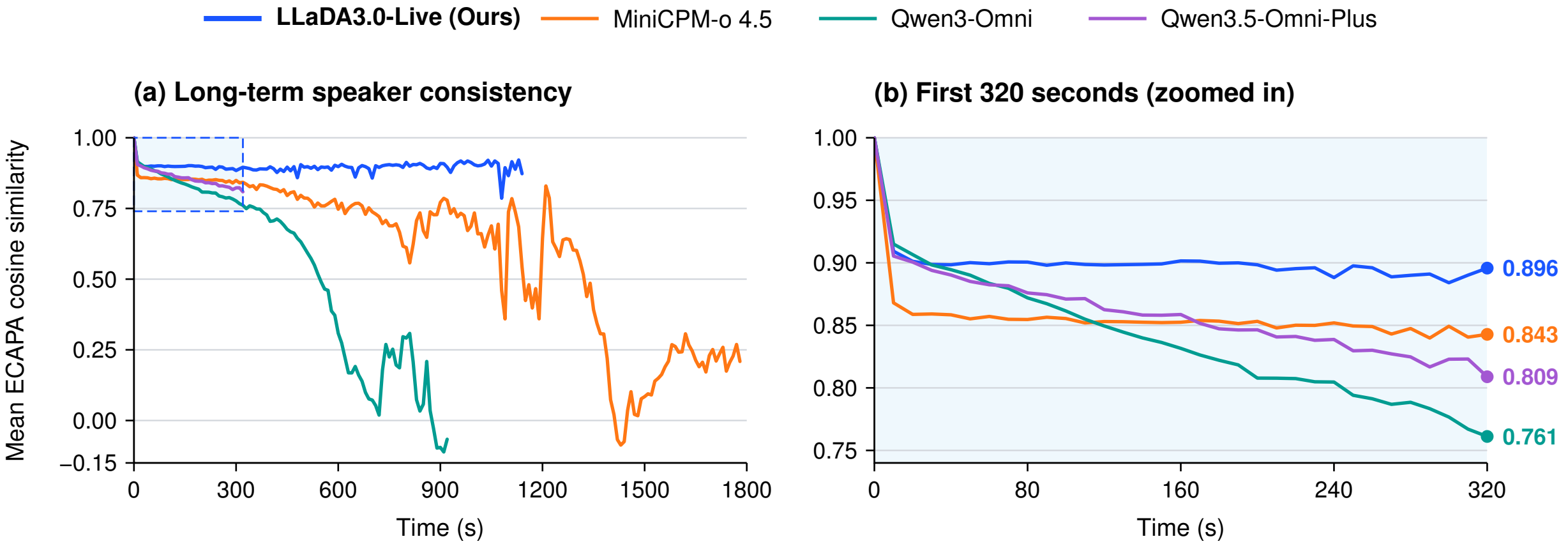}
    \caption{Long-term speaker consistency on Long-TTS-Eval.
Mean ECAPA cosine similarity is computed at 10-second intervals
using the first 10 seconds of each synthesized utterance as the
reference. Panels (a) and (b) show the full generation duration
and the first 320 seconds, respectively. MiniCPM-o~4.5 exhibits over-generation, whereas Qwen3.5-Omni-Plus terminates
prematurely, resulting in markedly different output durations.}
    \label{fig:voice-consistency}
\end{figure}

\begin{figure}[!tb]
  \centering
  \includegraphics[width=\linewidth]{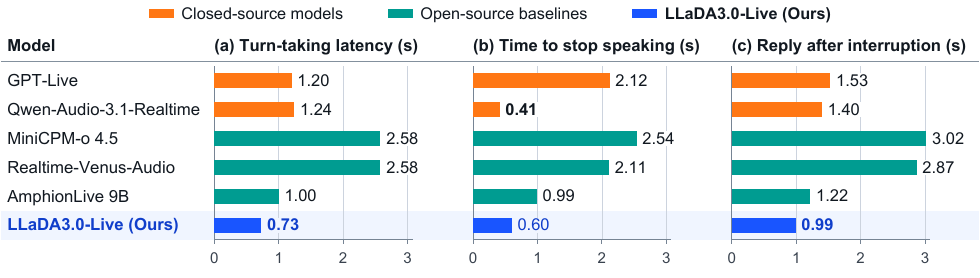}
\caption{
    Interaction latency on Full-Duplex-Bench in seconds.
    \textbf{(a)} FDB~v1.0 Smooth Turn-Taking (CANDOR) reports mean response latency (``Latency'') from the end of the user's turn to the start of the assistant's reply.
    FDB~v1.5 User Interruption (USER\_INTR) measures two intervals. \textbf{(b)} Stop latency (``Stop'') starts when the user interrupts
    and ends when the assistant stops speaking. \textbf{(c)} Response latency (``Next'') starts when the user finishes
    interrupting and ends when the assistant begins its next reply. Hosted API latencies exclude measured network round-trip time.}
  \label{fig:llada-interaction-latency}
\end{figure}

\noindent\textbf{Long-form synthesis.}
On Long-TTS-Eval, LLaDA3.0-Live achieves the lowest reported error
rates in both languages. Compared with MiniCPM-o~4.5, the improvement
is modest for Chinese (6.70\% vs.\ 6.97\% CER) and much larger for
English (5.33\% vs.\ 12.99\% WER).
Figure~\ref{fig:voice-consistency}(a) shows that Qwen3.5-Omni-Plus
stops early and MiniCPM-o~4.5 continues beyond the target text.
To compare speaker consistency over the same duration, we examine
the first 320\,s of speech in Figure~\ref{fig:voice-consistency}(b).
At 320\,s, the mean ECAPA cosine similarity to the initial 10\,s
is 0.896 for LLaDA3.0-Live and 0.843 for the strongest baseline.

\noindent\textbf{Instruction following.}
LLaDA3.0-Live ranks first or ties for first on all six attributes
in Table~\ref{tab:talker-instruction-following}.
Success rates reach 100\% for pitch, speaking rate, and emotion
and 99.33\% for loudness. The largest margins over GPT-Realtime-2
come from nonverbal expression (83.82\% vs.\ 77.64\%) and dialect
control (58.40\% vs.\ 28.20\%). Despite the gain of 30.20 percentage
points, dialect control remains the most difficult of the six attributes.

\noindent\textbf{Streaming performance.}
The Talker produces the first audio frame approximately 10\,ms after
synthesis begins. Across all four response-length groups, no sample
exhibited a break at a chunk boundary or a playback stall longer
than one second.

\begin{table}[!tb]
\centering
\renewcommand{\arraystretch}{1.1}
\setlength\tabcolsep{5.0pt}

\caption{Comparison of performance on the $\tau$-Voice (half-duplex) benchmark. All results are reported in pass@1 (\%). Higher is better ($\uparrow$) for all metrics.}
\resizebox{\linewidth}{!}{%
\begin{tabular}{l c c c c c}
\toprule
& & \multicolumn{4}{c}{\textbf{$\tau$-Voice}} \\
\cmidrule(lr){3-6}
\textbf{Model} & \textbf{\# Params} & \textbf{Retail} $\uparrow$ & \textbf{Airline} $\uparrow$ & \textbf{Telecom} $\uparrow$ & \textbf{Overall} $\uparrow$ \\
\midrule
\multicolumn{6}{l}{\textbf{Closed-source Models}} \\
\midrule
GPT-Realtime-2                        & -         & 43.0 & 56.0 & 32.5 & 41.0 \\
Grok-Voice-Think-Fast 1.0             & -         & 62.3 & 66.0 & 73.7 & 67.6 \\
Qwen-Audio-3.0-Realtime               & -         & 72.8 & 64.0 & 90.4 & 78.4 \\
Qwen-Audio-3.1-Realtime               & -         & 73.7 & 74.0 & 93.9 & 82.0 \\
\midrule
\multicolumn{6}{l}{\textbf{Open-source Models}} \\
\midrule
NemotronLabs-VoiceChat                & 9B       & 0.9  & 18.0 & 0.9  & 4.0  \\
Realtime-Venus-Audio                  & 9B        & 4.4  & 38.0 & 0.0  & 8.6  \\
MiniCPM-o 4.5                         & 9B        & 6.1  & 42.0 & 0.0  & 10.1 \\
PersonaPlex                           & 7B        & 5.3  & 46.0 & 1.8  & 11.2 \\
Freeze-Omni                           & 7B        & 5.3  & 44.0 & 3.5  & 11.5 \\
Gander                                & 9B        & 6.1  & 40.0 & 8.8  & 13.3 \\
AmphionLive 4B                    & 4B        & 7.9  & 44.0 & 8.8  & 14.7 \\
AmphionLive 9B                    & 9B        & 21.1 & 40.0 & 18.4 & 23.4 \\
\rowcolor{tbarc}
\textbf{LLaDA3.0-Live (Ours)}            & 7.9B / 1.3B   & 5.3    & 32.0    & 27.2    & 19.1    \\
\bottomrule
\end{tabular}}
\label{table:tau_voice}
\end{table}

\subsubsection{Duplex Interaction}
\label{sec:live_duplex}
\textbf{Conversational dynamics.}
LLaDA3.0-Live ranks first among open-source systems on the Artificial Analysis Intelligence Index Conversational Dynamics benchmark (Table~8). Its average score of 0.943 exceeds those of PersonaPlex (0.910) and GPT-Realtime (0.939). It is the only open-source system to score at least 0.90 on all four measures. Compared with AmphionLive 9B, it handles mid-turn pauses more accurately (0.92 vs. 0.71) and scores slightly lower on turn-taking (0.97 vs. 0.98). The largest gain over PersonaPlex comes from backchannels, where the assistant should continue speaking through a brief acknowledgment (0.97 vs. 0.88). When the user interrupts to take the floor, PersonaPlex performs better (0.94 vs. 0.91).

\textbf{Interaction latency.}
LLaDA3.0-Live is the only system in Figure~6 with mean latencies below one second on all three measures. On FDB v1.0, it begins replying 0.73\,s after the user finishes a turn. On FDB v1.5, it stops speaking 0.60\,s after the user begins interrupting and begins its next reply 0.99\,s after the user finishes interrupting. Its turn-taking and post-interruption reply latencies are the lowest among the evaluated systems, 0.27\,s and 0.23\,s shorter than those of AmphionLive 9B, respectively. Qwen-Audio-3.1-Realtime is the only system that stops speaking faster (0.41\,s vs. 0.60\,s), but it takes longer to reply after an interruption (1.40\,s vs. 0.99\,s).

\subsection{Task Delegation}
\label{sec:live_delegation}

\textbf{Full-duplex tool use.}
On Full-Duplex-Bench v3 (Table~\ref{table:fdb_v3}), a request passes only if the system selects exactly the required tools and supplies the correct arguments for every call. LLaDA3.0-Live achieves 53.0\% Pass@1 when paired with DeepSeek4.1-Flash or Ling3.3-Flash, and 49.0\% with Qwen3.5-9B. At 53.0\%, it achieves the highest Pass@1 among open-source systems, 1.0 percentage point above the 52.0\% reported for AmphionLive 9B (Li et~al., 2026).

\textbf{Tool selection and argument accuracy.}
Across the three backends, tool selection F1 ranges from 89.3\% to 93.8\%, consistently exceeding the 87.6\% achieved by GPT-Realtime. The ranking reverses for argument accuracy. Even with Ling3.3-Flash, our best backend on this measure, LLaDA3.0-Live trails GPT-Realtime by 7.5 percentage points (60.5\% vs.\ 68.0\%). GPT-Realtime also leads our best configurations by 7.0 points in Pass@1 (60.0\% vs.\ 53.0\%). These results suggest that extracting argument values from spoken requests remains a key challenge even when the system identifies the right tools.

\textbf{Multi-turn task completion.}
On the half-duplex $\tau$-Voice benchmark (Table~\ref{table:tau_voice}), LLaDA3.0-Live ranks second among open-source systems with an overall pass@1 of 19.1\%. The gap to AmphionLive 9B (23.4\%) varies considerably by domain. In telecom, LLaDA3.0-Live leads the open-source group at 27.2\%, 8.8 percentage points above AmphionLive 9B (18.4\%). It trails the same model by 8.0 points on airline tasks (32.0\% vs.\ 40.0\%). The largest deficit is in retail, where LLaDA3.0-Live completes only 5.3\% of tasks, compared with 21.1\% for AmphionLive 9B.

\begin{table}[!tb]
\centering
\providecolor{tbarc}{HTML}{F5F9FF}
\renewcommand{\arraystretch}{1.1}
\setlength{\tabcolsep}{4.5pt}
\caption{Task delegation on Full-Duplex-Bench v3 (\%). Higher is better for all metrics.}
\label{table:fdb_v3}
\resizebox{\linewidth}{!}{%
\begin{tabular}{l l c c c c}
\toprule
\textbf{System} & \textbf{Backend LLM} & \textbf{Tool} $\uparrow$ & \textbf{Arg.} $\uparrow$ & \textbf{Resp.} $\uparrow$ & \textbf{Pass@1} $\uparrow$ \\
\midrule

\multicolumn{6}{l}{\textbf{Closed-source Models}} \\
\midrule
GPT-Realtime                              & -                   & 87.6 & 68.0 & 79.2 & 60.0 \\

GPT-Realtime-2 (xhigh)           & -                   &    - &    - &    - & 58.0 \\
Gemini3.1-Flash-Live-Preview             & -                   & 81.7 & 58.8 & 71.8 & 54.0 \\
GPT-Realtime-2 (minimal)       & -                   &    - &    - &    - & 52.0 \\
Moss-Live                                 & -                   &    - &    - &    - & 51.0 \\
Qwen3.5-Omni-Plus-Realtime      & -                   &    - &    - &    - & 50.0 \\
Gemini2.5-Live                           & -                   & 78.6 & 59.3 & 55.4 & 49.0 \\
Qwen-Audio-3.1-Realtime     & -                   &    - &    - &    - & 49.0 \\

Grok-Voice                                & -                   & 79.7 & 54.2 & 61.7 & 43.0 \\
Ultravox v0.7                             & -                   & 79.4 & 51.3 & 51.0 & 41.0 \\
\midrule
\multicolumn{6}{l}{\textbf{Open-source Models}} \\
\midrule
AmphionLive 4B            & -                   &    - &    - &    - & 38.0 \\
AmphionLive 9B         & -                   &    - &    - &    - & 52.0 \\
Duopra                                    & DeepSeek4.1-Flash            & 71.8 & 55.0 & 69.0 & 49.3 \\
DuplexAgent-RSI                           & -                   & 97.4 & 57.0 &    - & 47.0 \\
Duopra                                    & Qwen3-8B            & 81.8 & 57.0 & 70.6 & 44.7 \\

Realtime-Venus-Audio                      & -                   & 82.0 & 52.2 &    - & 42.0 \\
Gander                                    & GPT-5.6             & 75.9 & 50.3 & 49.0 & 40.0 \\

NemotronLabs-VoiceChat                & -                   & 82.5 & 42.2 &    - & 33.0 \\

Gander                       & -                   &    - &    - &    - & 21.0 \\

\midrule
\rowcolor{tbarc}
\textbf{LLaDA3.0-Live (Ours)}             & Qwen3.5-9B         & 89.3& 55.8 &    49.0 & 49.0 \\
\rowcolor{tbarc}
\textbf{LLaDA3.0-Live (Ours)}             & Ling3.3-Flash      & 93.4 & 60.5 &    49.0  & 53.0 \\
\rowcolor{tbarc}
\textbf{LLaDA3.0-Live (Ours)}             & DeepSeek4.1-Flash  & 93.8 & 60.3 &    49.0  & 53.0 \\
\bottomrule
\end{tabular}}%
\end{table}

\subsection{Ablation Study on Self-Speculative Decoding}

\begin{figure}[!tb]
    \centering
    \includegraphics[width=\linewidth]{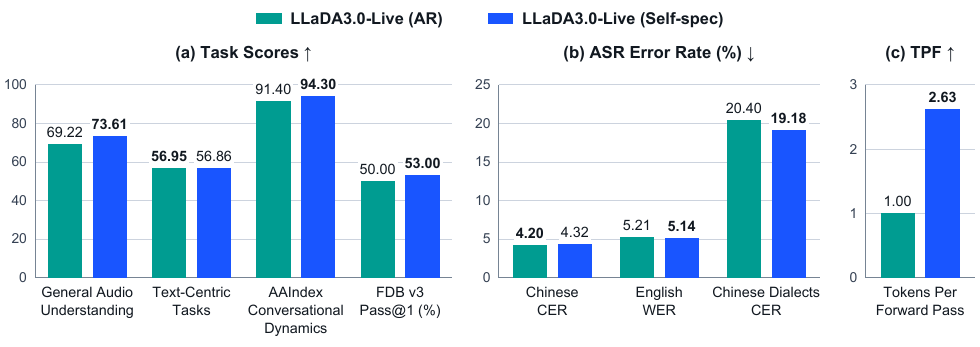}
    \caption{\textbf{Autoregressive (AR) and self-speculative (Self-spec) variants of LLaDA3.0-Live.}
    (a) Task scores, including the Artificial Analysis Intelligence Index Conversational Dynamics score and Full-Duplex-Bench v3 Pass@1.
    (b) CER for Chinese and Chinese dialects, and WER for English.
    (c) Mean number of tokens generated per forward pass (TPF).
    Bold values indicate the better result for each metric.}
    \label{fig:llada3-ar-selfspec}
\end{figure}

We further investigate the impact of self-speculative decoding on
model capabilities and decoding efficiency. The AR variant is obtained
by directly post-training the autoregressive Thinker checkpoint from
the end of the long-context pre-training stage (S2). The
self-speculative variant (Self-spec) additionally undergoes Stage 3
(S3) pre-training, which jointly optimizes the autoregressive (AR)
and block diffusion (BD) objectives, before post-training. Both
variants share exactly the same post-training data and pipeline.
During evaluation, the AR variant employs standard autoregressive
decoding, whereas Self-spec utilizes self-speculative decoding.
Consequently, the observed performance differences reflect the
combined effects of S3 pre-training and the decoding strategy.

As shown in Figure~\ref{fig:llada3-ar-selfspec}, Self-spec generates
an average of 2.63 tokens per forward pass (TPF), compared with 1.00
for AR, reducing the number of sequential decoding forward passes
by approximately 62\% for the same output length. Since the latency
of each forward pass may differ between the two variants, TPF alone
does not directly determine the end-to-end speedup.
Beyond decoding efficiency, Self-spec also demonstrates improvements
across several core capabilities. Specifically, it improves the
general audio understanding score from 69.22 to 73.61 and the
Artificial Analysis Intelligence Index Conversational Dynamics
benchmark score from 91.40 to 94.30, while increasing Pass@1 on
Full-Duplex-Bench v3 from 50.00\% to 53.00\%.
Performance on text-centric tasks remains largely unchanged
(56.95 vs.\ 56.86 for AR and Self-spec, respectively).
For speech recognition, Self-spec reduces English ASR WER from
5.21\% to 5.14\% and Chinese dialect ASR CER from 20.40\% to
19.18\%, with only a slight increase in Chinese ASR CER from
4.20\% to 4.32\%. Overall, these results demonstrate that
incorporating block diffusion training and self-speculative decoding
substantially improves decoding efficiency while preserving or
enhancing most of the evaluated capabilities.

\subsection{LLaDA-Live to LLaDA-Dive}
\label{sec:live_to_dive}

We pair LLaDA3.0-Live with Agent-Venus-35BA3B~\citep{venus2026agentvenus}
to let users steer desktop tasks by voice. LLaDA3.0-Live continues
listening while Agent-Venus operates the GUI. When the client detects
new speech, it pauses execution. If the user changes the request,
LLaDA3.0-Live issues a revised instruction and Agent-Venus resumes
from the current screen.

\begin{figure}[H]
  \centering
  \includegraphics[width=0.85\linewidth]{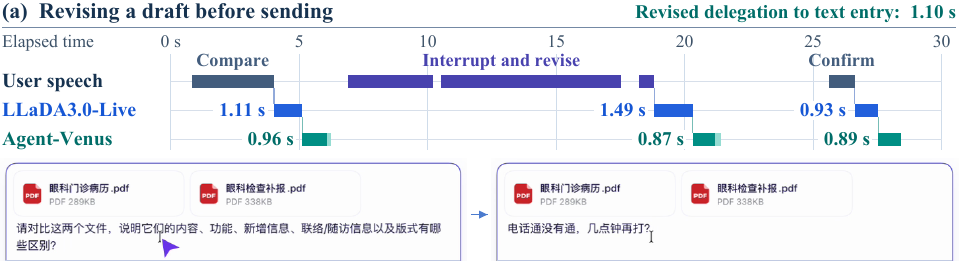}\par
  \vspace{0.2em}
  \includegraphics[width=0.85\linewidth]{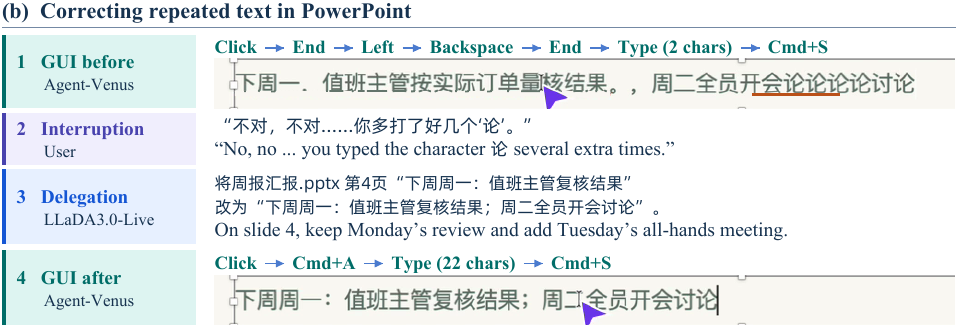}
  \caption{\textbf{Spoken interventions during GUI execution.}
(a) The user revises a draft while keeping both simulated clinical
documents attached. Blue bars show the delay from speech offset to
delegation receipt. Dark teal bars show the delay from receipt to
the first click command. Light teal extends to the text entry command.
(b) The user flags a repeated character (underlined in orange).
LLaDA3.0-Live delegates a full-line replacement. Agent-Venus selects
the text, rewrites it, and saves the slide. Selected actions are shown.}
  \label{fig:live_to_dive}
\end{figure}

Figure~\ref{fig:live_to_dive} illustrates two interventions. In the
first, the user changes the question in a draft while keeping both
PDFs attached, then asks the agent to send it. In the second, the
user notices a repeated character on a PowerPoint slide and interrupts
the agent to correct it. In this system, the GUI agent must wait for the voice model to delegate a revised task. To reduce this delay, we plan to develop
LLaDA-Dive, a native full-duplex GUI model with a single Thinker
that jointly processes speech and screen observations to decide
when to respond and how to act.

\section{Conclusion and Limitations}

In this technical report, we present LLaDA3.0-Live, an open-source speech-to-speech model unifying native full-duplex interaction and asynchronous agent collaboration within a streaming architecture. By jointly optimizing autoregressive and block diffusion objectives in a shared backbone and output head, LLaDA3.0-Live achieves diffusion-powered self-speculative decoding without a separate draft model, reducing sequential decoding overhead. Alongside an expressive Talker with approximately 10~ms first-frame latency and fine-grained control, the model integrates with computer-use agents such as Agent-Venus to support cross-application operations with real-time voice intervention. Experimental results show that LLaDA3.0-Live excels in full-duplex interaction, agentic delegation, streaming speech synthesis, and inference efficiency. Specifically, it scores 94.3 on the Artificial Analysis Intelligence Index Conversational Dynamics benchmark (600~ms interruption and 990~ms resumption latencies) and 53 on Full-Duplex-Bench v3, while surpassing GPT-Realtime-2 in streaming TTS quality.

Despite these advances, LLaDA3.0-Live still has certain limitations in model
scale and modality coverage. Its relatively compact language backbone may
constrain its reasoning capabilities and performance on complex, long-horizon
tasks. Future work will explore further scaling up the model while preserving
inference efficiency and low-latency interaction. Furthermore, we plan to
evolve the real-time frontend interaction model toward native omni-modal
perception by directly integrating streaming audio, video, and visual context
into a unified interaction framework, thereby enabling continuous omni-modal
understanding, visually grounded agentic actions, and proactive interaction
across dynamic physical and digital environments.

\clearpage
\bibliographystyle{antgroup}
\bibliography{reference}

\end{document}